\documentclass[twocolumn]{aastex701}
\usepackage{amsmath}
\usepackage{physics}

\newcommand{\smr}[1]{#1}

\begin{document}

\title{Magnetic Flux Tubes in Black Hole Accretion Flows and Their Role in Powering Sgr A* Flares}

\correspondingauthor{\\
$^{*}$Braden Seefeldt-Gail: \href{mailto:braden.gail@mail.utoronto.ca}{braden.gail@mail.utoronto.ca} \\
$^{\dagger}$NASA Hubble Fellow
}

\author[orcid=0009-0001-1040-4784,gname=Braden, sname=Seefeldt-Gail]{Braden Seefeldt-Gail}
\affiliation{Canadian Institute for Theoretical Astrophysics, University of Toronto, 60 St. George Street, Toronto, ON M5S 3H8, Canada}
\affiliation{David A. Dunlap Department of Astronomy and Astrophysics, University of Toronto, 50 St. George Street, Toronto ON, M5S 3H4, Canada}
\affiliation{Dunlap Institute for Astronomy and Astrophysics, University of Toronto, 50 St. George Street, Toronto ON, M5S 3H4, Canada}
\email{braden.gail@mail.utoronto.ca}  

\author[orcid=0000-0002-9156-2249,gname=Sebastiano, sname=von Fellenberg]{Sebastiano Daniel von Fellenberg} 
\affiliation{Canadian Institute for Theoretical Astrophysics, University of Toronto, 60 St. George Street, Toronto, ON M5S 3H8, Canada}
\affiliation{Max-Planck-Institut für Extraterrestrische Physik, Gießenbachstraße 1
D-85748 Garching, Germany}
\email{sefe@mpe.mpg.de}

\author[orcid=0000-0002-2825-3590,gname=Koushik, sname=Chatterjee]{Koushik Chatterjee} 
\affiliation{Canadian Institute for Theoretical Astrophysics, University of Toronto, 60 St. George Street, Toronto, ON M5S 3H8, Canada}
\email{kchatt@cita.utoronto.ca}

\author[orcid=0000-0001-9073-8591,gname=Evgeny, sname=Gorbunov]{Evgeny A. Gorbunov} 
\affiliation{Kavli Institute for Particle Astrophysics and Cosmology, Stanford University, Stanford, CA 94305, USA}
\affiliation{Institute for Research in Electronics and Applied Physics, University of Maryland, College Park, MD 20742, USA}
\email{ggorbs@stanford.edu}

\author[orcid=0000-0002-7301-3908,gname=Bart, sname=Ripperda]{Bart Ripperda} 
\affiliation{Canadian Institute for Theoretical Astrophysics, University of Toronto, 60 St. George Street, Toronto, ON M5S 3H8, Canada}
\affiliation{David A. Dunlap Department of Astronomy and Astrophysics, University of Toronto, 50 St. George Street, Toronto ON, M5S 3H4, Canada}
\affiliation{Department of Physics, University of Toronto, 60 St. George Street, Toronto, ON M5S 1A7, Canada}
\affiliation{Perimeter Institute for Theoretical Physics, 31 Caroline St. North, Waterloo, ON N2L 2Y5, Canada}
\email{ripperda@cita.utoronto.ca}

\author[orcid=0000-0001-7801-0362,gname=Alexander, sname=Philippov]{Alexander Philippov} 
\affiliation{Kavli Institute for Particle Astrophysics and Cosmology, Stanford University, Stanford, CA 94305, USA}
\affiliation{Department of Physics, University of Maryland, College Park, MD 20742, USA}
\email{sashaph@umd.edu}

\author[orcid=0000-0003-1984-189X,gname=Gibwa, sname=Musoke]{Gibwa Musoke} 
\affiliation{Canadian Institute for Theoretical Astrophysics, University of Toronto, 60 St. George Street, Toronto, ON M5S 3H8, Canada}
\email{gmusoke@cita.utoronto.ca}

\author[orcid=0000-0002-0947-569X,gname=Sophia, sname=Sánchez-Maes]{Sophia Sánchez-Maes} 
\affiliation{Klipsch School of Electrical and Computer Engineering, New Mexico State University, Las Cruces, NM 88001, USA}
\affiliation{Institute for Research in Electronics and Applied Physics, University of Maryland, College Park, MD 20742, USA}
\email{sophias@nmsu.edu}

\author[orcid=0000-0003-0220-5723,gname=Sean, sname=Ressler]{Sean Ressler} 
\affiliation{Department of Physics \& Astronomy, University of Tennessee, Knoxville, 1408 Circle Dr \#401, Knoxville, TN 37996, USA}
\affiliation{Canadian Institute for Theoretical Astrophysics, University of Toronto, 60 St. George Street, Toronto, ON M5S 3H8, Canada}
\email{sressler@cita.utoronto.ca}

\author[orcid=0000-0001-9199-7771,gname=James, sname=Beattie]{James R. Beattie$^\dagger$} 
\affiliation{School of Natural Sciences, Institute for Advanced Study, 1 Einstein Drive, Princeton, NJ 08540, USA}
\affiliation{Department of Astrophysical Sciences, Peyton Hall, Princeton University, Princeton, NJ 08540, USA}
\affiliation{Canadian Institute for Theoretical Astrophysics, University of Toronto, 60 St. George Street, Toronto, ON M5S 3H8, Canada}
\email{$^\dagger$NASA Hubble Fellow}

\author[orcid=0000-0003-1857-4101,gname=Subhrat, sname=Praharaj]{Subhrat Praharaj} 
\affiliation{Anton Pannekoek Institute, University of Amsterdam, Science Park 904, 1098 XH Amsterdam, The Netherlands}
\affiliation{Gravitation Astroparticle Physics Amsterdam (GRAPPA) Institute, University of Amsterdam, Science Park 904, 1098 XH Amsterdam, The Netherlands}
\email{s.praharaj@uva.nl}

\author[orcid=0000-0003-4475-9345,gname=Matthew, sname=Liska]{Matthew Liska} 
\affiliation{Center for Relativistic Astrophysics, Georgia Institute of Technology, Howey Physics Bldg., 837 State Street NW, Atlanta, GA 30332, USA}
\email{mliska3@gatech.edu}


\begin{abstract}
Sagittarius A* (Sgr~A*) exhibits daily X-ray flares and several near-infrared (NIR) flares per day, with astrometry localizing them to compact regions within $\sim10$ gravitational radii ($r_g$) of the black hole. Magnetic reconnection during flux eruptions in magnetically arrested disks is a leading explanation, but whether it can account for the observational constraints remains uncertain. We identify and track the magnetic flux tubes produced by these eruptions in general relativistic magnetohydrodynamic simulations that vary black hole spin and the angular momentum of the accreting gas, measuring their orbits, sizes, field strengths, and magnetizations. Tubes in flows with angular momentum circularize and complete several orbits, but with periods of $\sim2$--9\,hours, several times longer than the $\approx1$\,hour duration of the flares, with tubes in retrograde flows orbiting the fastest. Tubes expand as they migrate outward into lower disk pressure, weakening their field from $\sim60$--100\,G to $\sim20$\,G and their mean magnetization to $\sim0.1$, while their most magnetized plasma remains concentrated at their boundaries. Using results from existing kinetic simulations, we suggest that mass-loaded reconnection in the equatorial current sheet can inject the NIR-emitting electrons at the onset of a flare, but does not last as long as the observed flares. Rayleigh--Taylor-instability-driven reconnection and turbulence at the tube boundaries can then sustain the NIR-emitting electrons until the declining magnetization shuts the acceleration off. In this model, a single tube could power a typical NIR flare for up to $\approx2$\,hours. The X-ray emission requires a higher magnetization and therefore ends first, explaining why observed X-ray flares always have NIR counterparts.
\end{abstract}


\section{Introduction}\label{sec:Intro}
Sagittarius A* (Sgr~A*), the supermassive black hole at the centre of our Milky Way, has been observed to flare in the X-ray and near-infrared (NIR) for over two decades \citep{Baganoff2001, Genzel2003, Ghez2004}. X-ray flares occur about once per day, always with NIR counterparts when both bands are observed \citep{Neilsen2013, Boyce2019}, while NIR flares occur several times per day \citep{Genzel2003, Yusef-Zadeh2025}. The NIR flux can vary by factors of two to nine within $\Delta t \sim$ one to two minutes \citep{Do2019, Yusef-Zadeh2025}, which, by causality, limits the emitting region to $R \lesssim c\,\Delta t \approx 3$--$6\,r_g$, where $c$ is the speed of light, $r_g \equiv GM_\bullet/c^2$ is the gravitational radius, $G$ is the gravitational constant, and $M_\bullet$ is the mass of Sgr~A*. These rapid flares therefore provide a direct window into the physical processes governing the innermost accretion flow.

Near-infrared interferometry with the GRAVITY instrument has since enabled the tracking of the flaring region with tens of microarcsecond precision. \citet{Gravity2018} observed that during bright flares, which last about an hour, the centroid traces roughly one clockwise loop of ${\sim}150\,\mu$as, accompanied by a rotation of the polarization angle. Fitting orbits to an ensemble of flares observed between 2018 and 2022, \citet{Gravity2023} placed this motion at $\approx9\,r_g$, viewed at an inclination of $\approx155^\circ$. \citet{Wielgus2022} and \citet{Michail2026} also observed clockwise $Q$--$U$ loops with periods of ${\sim}50$--70\,min at millimetre wavelengths, after an X-ray flare and during a mid-infrared flare respectively, implying radii of $\approx 8$--$11\,r_g$. These radii assume Keplerian motion, however, and fits that leave the orbital velocity free do not agree with this assumption \citep{Matsumoto2020, Yfantis2024a, Yfantis2024b}.

The spectral and polarimetric properties of the flares constrain both the radiation mechanism and the particles responsible for the emission. In the NIR, the flares are linearly polarized at the 10--40\% level, indicative of synchrotron emission in an ordered magnetic field \citep{Trippe2007, Genzel2010}. Bright flares exhibit spectra that rise in $\nu L_\nu$, where $L_\nu$ is the specific luminosity at frequency $\nu$. This is consistent with optically thin synchrotron emission from a power-law distribution of electrons with Lorentz factors of $\gamma \sim 10^{3}$ \citep{Hornstein2007, GRAVITY2021}, far exceeding those of the thermal electrons responsible for the quiescent radio and millimetre emission \citep{EHT2022V}. Mid-infrared spectroscopy with JWST has further revealed the spectrum steepening as a flare decays, as expected from synchrotron cooling \citep{vonFellenberg2025, Michail2026}, with the cooling time implying magnetic fields of $\approx40$--$70$\,G \citep{vonFellenberg2025, Yusef-Zadeh2025}. Synchrotron emission is also generally favoured for the X-ray flares, whose spectra are steeper than those in the NIR by the amount expected from a synchrotron cooling break, allowing the simultaneous emission in both bands to be described by a single electron population \citep{DoddsEden2009, Ponti2017, GRAVITY2021}. Inverse-Compton scenarios are, by contrast, typically disfavoured, as producing the X-rays through synchrotron self-Compton scattering requires magnetic fields of ${\sim}10^{3}$--$10^{4}$\,G and electron densities of ${\sim}10^{10}$--$10^{13}\,{\rm cm^{-3}}$ confined to regions much smaller than an $r_g$, while external Compton scattering requires seed photon densities orders of magnitude above those provided by the quiescent accretion flow \citep{DoddsEden2009, Ponti2017, GRAVITY2021}. How the nonthermal electrons are injected, accelerated, and replenished throughout a flare nonetheless remains an open question, particularly given their short synchrotron cooling times \citep{Barriere2014}.

Addressing these questions requires an understanding of the accretion flow and magnetic field in which the flares originate. Although the winds of massive young stars in the central parsec supply Sgr~A* with ${\sim}10^{-6}$--$10^{-5}\,M_\odot\,{\rm yr^{-1}}$ of gas near the Bondi radius \citep{Baganoff2003,Quataert2004, Martins2007,Cuadra2008,YZ2017}, Faraday rotation measurements limit the accretion rate near the event horizon to $\sim10^{-9}$--$10^{-7}\,M_\odot\,{\rm yr^{-1}}$ \citep{Bower2003, Marrone2007}. Simulations of the observed stellar winds attribute this low accretion rate to their broad distribution of angular momentum, with only the low-angular-momentum tail accreting while the remainder feeds an outflow \citep{Ressler2018}. Later work has argued that this suppression of the accretion rate is a general feature of hot, turbulent accretion flows, rather than being specific to the stellar winds \citep{Xu2023,Lalakos2025}. The low accretion rate, together with a luminosity of only ${\sim}10^{-9}$ of the Eddington luminosity, indicates a hot, radiatively inefficient accretion flow in which the electrons are cooler than the ions \citep{Narayan1995, Yuan2003, Yuan2014}. The magnetic field threading the inner regions of this flow is constrained more directly by polarimetry. A single $Q$--$U$ loop observed per astrometric orbit of the NIR flares indicates a predominantly poloidal field viewed at moderate inclination \citep{GRAVITY2020c, Gravity2023}. Together with the 2017 ALMA loop \citep{Wielgus2022} and the polarized Event Horizon Telescope (EHT) images \citep{EHT2024VIII}, this points to an ordered, predominantly vertical field near the event horizon that is strong enough to influence the flow dynamics.

Such a field configuration is characteristic of a magnetically arrested disk \citep[MAD;][]{Igumenshchev2003, Narayan2003}, in which poloidal magnetic flux advected inward by the accretion flow accumulates on the black hole until its pressure balances the ram pressure of the inflowing gas \citep{Tchekhovskoy2011, McKinney2012}. Excess flux is then expelled through quasi-periodic flux eruptions every ${\sim}10^{3}$--$10^{4}\,r_g/c$ (${\sim}6$--60\,h) that displace the disk and leave behind low-density, highly magnetized regions \citep{Igumenshchev2008, Chatterjee2022}. MADs are favoured in EHT comparisons with general relativistic magnetohydrodynamic (GRMHD) models, despite being more variable than the 230\,GHz observations \citep{EHT2022V, EHT2024VIII}, and naturally form in simulations fed by the observed stellar winds \citep{Ressler2020}.

During an eruption, the disk is pushed away from the black hole, leaving a transient, low-density magnetosphere in which the oppositely directed fields of the two jets meet in an equatorial current sheet extending to ${\sim}5$--$10\,r_g$ \citep{Ripperda2022}. Reconnection in this sheet provides a natural mechanism to accelerate electrons \citep{Hakobyan2023} and ejects the excess flux as flux tubes, which are hot, low-density, vertically magnetized structures that orbit within the disk. Both the reconnection \citep{Ripperda2020, Ripperda2022} and the tubes it produces \citep{Dexter2020, Porth2021} have been proposed as the origin of the flares of Sgr~A*. Such orbiting, vertically threaded structures naturally connect to the astrometric and polarimetric constraints above \citep{Wielgus2022}.
 
\citet{Dexter2020} found that dissipation at the boundaries of these erupted, magnetically dominated regions can produce NIR flares with durations and amplitudes comparable to those observed, along with a continuous rotation of the centroid and polarization angle. \citet{Porth2021} found that flux tubes around prograde and retrograde black holes contain sufficient magnetic energy to power both NIR and X-ray flares, but orbit at substantially sub-Keplerian rates, in tension with GRAVITY. Flux eruptions have also been used to model X-ray flares \citep{Scepi2022} and millimetre $Q$--$U$ loops \citep{Najafi-Ziyazi2024}. \citet{Zhdankin2023} showed that the magnetic Rayleigh--Taylor instability at the tube boundary, where the dense disk protrudes into the dilute tube, can accelerate electrons into a power law capable of producing the NIR emission. These studies have largely been restricted to
rotationally supported tori at resolutions or durations that limit how long, and in how much detail, individual tubes can be followed. It therefore remains unclear whether flux tubes can reproduce the observed kinematics, where and how electrons are injected and remain continuously energized given their short cooling times, what terminates the emission, and how these properties depend on black hole spin and the angular momentum of the accreting gas.
 
In this work, we address these questions using high-resolution 3D GRMHD simulations spanning black hole spin and the angular momentum of the accreting gas, from rotationally supported tori to zero-angular-momentum and wind-fed inflows \citep{Liska2022,Ressler2023}. We track individual flux tubes throughout their lifetimes, in some cases for more than three orbits, measuring their kinematics, size, field strength, and magnetization in physical units, and combine these with results from kinetic simulations to assess which mechanisms can accelerate the emitting electrons and what shuts this acceleration off.

\section{Numerical Setup}\label{sec:numerical-setup}
We perform standard torus \citep[e.g.][]{Ripperda2022} and \smr{magnetized} Bondi\smr{-like} \citep[e.g.][]{Ressler2021,Lalakos2024,Galishnikova2025} simulations of magnetically arrested accretion in ideal GRMHD using the \texttt{H-AMR} code \citep{Liska2022}, and supplement them with the \texttt{Athena++} \citep{White2016, Stone2020} wind-fed simulations of \citet{Ressler2023}. \smr{For the \texttt{H-AMR} simulations,} the equations are evolved in spherical Kerr--Schild coordinates ($r$, $\theta$, $\phi$), with outflow, transmissive, and periodic boundary conditions applied in the radial, polar, and azimuthal directions, respectively. The radial grid is uniform in $\log r$ and extends to $10{,}000\,r_g$, while $\theta$ and $\phi$ are sampled uniformly over $[0,\pi]$ and $[0,2\pi]$. To relax the timestep constraint from cell squeezing near the polar axis, three levels of azimuthal derefinement are applied within $7.5^\circ$ of each pole. Two further levels of static azimuthal refinement are applied away from the poles, yielding an effective resolution of $N_r \times N_\theta \times N_\phi = 2016 \times 1056 \times 1024$ within $60^\circ$ of the midplane for all runs presented hereafter. This grid is fixed in time and extends over all radii, so that the resolution is not reduced near the event horizon.

To explore how black hole spin and disk angular momentum affect the properties of the ejected flux tubes, we simulate five configurations probing these parameters at their extremes. For the high-angular-momentum regime, the plasma is initialized in a Fishbone \& Moncrief equilibrium torus \citep{Fishbone1976} with inner edge $r_{\rm in} = 20\,r_g$ and density maximum at $r_{\rm max} = 41\,r_g$. A single poloidal magnetic field loop is seeded via the vector potential
\begin{equation}
    A_{\phi} \propto \max \left[\frac{\rho}{\rho_{\rm max}}\left(\frac{r}{r_{\rm in}} \sin\theta \right)^3 e^{-r/400}-0.2,\ 0\right].
\end{equation}
This configuration is run for three values of the dimensionless black hole spin, $a \in \{-0.9375,\ 0,\ 0.9375\}$.

For the low-angular-momentum regime, the plasma is initialized as a static, isotropic atmosphere of uniform density, which therefore carries zero net angular momentum \citep{Bondi1952,Pen2003,Pang2011,Ressler2021,Lalakos2024,Galishnikova2025}. The interior of the Bondi radius, $r_{\rm B} = 100\,r_g$, is initialized to near-vacuum floor values, mitigating the initial conditions' impact on the late-time evolution of the inner region. The magnetic field for the Bondi case is seeded via the purely poloidal vector potential
\begin{equation}
    A_{\phi,\text{Bondi}} \propto \max \left[\left(r^2 - r_{\rm B}^2\right)\sin^2\theta,\ 0\right],
\end{equation}
which vanishes at $r = r_{\rm B}$ and naturally confines the field to the exterior atmosphere. Far from the Bondi radius, $A_\phi\propto r^2\sin^2\theta$ describes a uniform vertical field, while closer in the field lines bend around the sphere $r = r_{\rm B}$, to which they are tangent, so that no magnetic flux initially threads the evacuated interior. This configuration is run for two spin values, $a \in \{0,\ 0.9375\}$.

In all five simulations, the magnetic field is normalized to a plasma beta $\beta \equiv 8\pi p /b^2 = 100$, where $p$ is the gas pressure and $b$ is the magnitude of the comoving magnetic field four-vector $b^\mu$. All runs adopt an ideal gas equation of state with adiabatic index $\gamma = 13/9$, and employ a density floor activated wherever the cold magnetization $\sigma \equiv b^2/\left( 4\pi \rho c^2\right) > 25$. A 2\% random pressure perturbation is applied to all initial conditions to break axisymmetry and seed the magneto-rotational instability \citep[MRI;][]{Balbus1991}, and all simulations are run for $10{,}000\,r_g/c$.

We also analyze the wind-fed simulations of \citet{Ressler2023}, which use a multiscale three-level cascade to span the full dynamic range of the accretion flow onto Sgr~A*. Specifically, a large-scale MHD simulation of the observed Wolf--Rayet stellar winds orbiting Sgr~A* provides initial conditions for an intermediate-scale MHD simulation, which in turn initializes a horizon-scale GRMHD simulation extending to $1600\,r_g$. The latter is evolved in Cartesian Kerr--Schild coordinates on a base grid of $128^3$ cells with 9 levels of static mesh refinement, the finest of which places a $128^3$ grid within $|x|,|y|,|z|\leq3.125\,r_g$. We analyze these simulations after interpolation onto a spherical Kerr--Schild grid of $N_r\times N_\theta\times N_\phi = 356\times128\times128$ cells, which is uniform in $\log r$ between $0.5$ and $1000\,r_g$ and uniform in $\theta$ and $\phi$. Initialized directly from the observed stellar winds, these simulations are more physically informed than torus or Bondi models, which motivates comparing them with ours. We analyze their non-tilted configurations with black hole spins $a \in \{0,\ 0.9375\}$.

\subsection{Conversion from code units}
We report simulation quantities in CGS units by scaling the scale-free simulations to Sgr~A*, with the black hole mass setting the length and time scales and the accretion rate setting the mass scale. We adopt a black hole mass for Sgr~A* of $M_\bullet = 4.15\times10^6\,M_\odot$ \citep{Gravity2019}, which sets the characteristic length and time scales $\mathcal{L}=GM_\bullet/c^2=6.13\times10^{11}$~cm and $\mathcal{T}=GM_\bullet/c^3=20.4$~s.

For each simulation, we calculate the dimensionless mass accretion rate,
\begin{equation}
    \dot{M}_{\rm sim} = -\int_0^{2\pi}\int_0^{\pi} 
    \rho u^r \sqrt{-g}\,d\theta\,d\phi ,
\end{equation}
where $\rho$ is the density, $u^r$ is the radial component of the four-velocity, and $g$ is the determinant of the metric. The integral is evaluated at the event horizon radius at each time step, and the accretion rate is averaged over the latter half of the simulation, after the system has reached a quasi-steady state, to obtain the time-averaged accretion rate $\langle\dot{M}_{\mathrm{sim}}\rangle$.

The mass scale $\mathcal{M}$ is then set by matching the simulated accretion rate to that estimated for Sgr~A*, $\dot{M}_{\rm obs}=\langle\dot{M}_{\mathrm{sim}}\rangle\mathcal{M}/\mathcal{T}$. We adopt $\dot{M}_{\rm obs}=10^{-8}\,M_\odot\,\mathrm{yr}^{-1}$, which is consistent with the classic bound from Faraday rotation measurements \citep{Marrone2007}, horizon-scale wind-fed simulations \citep{Ressler2020}, and the range inferred from the EHT GRMHD analysis \citep{EHT2022V}. The resulting conversion factors for density, pressure, magnetic field strength, and temperature are $\rho_0=\mathcal{M}/\mathcal{L}^3$, $P_0=\mathcal{M}/(\mathcal{L}\mathcal{T}^2)$, $B_0=\sqrt{4\pi\mathcal{M}/(\mathcal{L}\mathcal{T}^2)}$, and $T_0=m_pc^2/k_B$, where $m_p$ is the proton mass and $k_B$ is Boltzmann's constant.

\section{Flux Tube Identification}\label{sec:flux-tube-identification}
Reconnection during flux eruptions expels vertical magnetic field from near the event horizon, forming large, coherent flux tubes (Figure~\ref{fig:render}). The initial reconnection event heats the surrounding plasma, which may consist of either disk material (protons and electrons) or jet material (pair plasma). The plasma that fills the flux tube is under-dense relative to the accretion disk, while remaining hot and magnetized. We exploit these properties, together with the tube's coherent vertical field and possible entrainment of jet material, to identify flux tubes within the simulation domain through a multi-step algorithm that combines threshold-based masking, magnetic field line tracing, and smoothing of the resulting mask to fill small gaps. The result is a labelled three-dimensional integer mask at each simulation snapshot, identifying which cells belong to each distinct flux tube. A detailed description of the algorithm, including the specific thresholds and numerical implementation, is given in Appendix~\ref{app:tube-finder}, and a representative example of the resulting masks is shown in Figure~\ref{fig:flux-tube-finder}.

\section{Flux Tube Anatomy}\label{sec:anatomy}
The tubes identified above are candidate sites of the flares of Sgr~A*, but whether they can power them depends on what they contain and how long they survive. The synchrotron emission of the entrained electrons is set by the strength and geometry of the confining magnetic field, the magnetization sets the energy available to accelerate them, and the forces acting on the tube determine where it orbits and when it is disrupted. We therefore establish how the tubes form (Section~\ref{sec:field-formation}), measure their plasma properties in Sgr~A* units (Section~\ref{sec:tube-quantities}), and identify the forces that confine them (Section~\ref{sec:force-balance}). Together, these connect the reconnection dynamics near the horizon to the physical conditions required to produce the flares, and provide the inputs to the acceleration mechanisms of Section~\ref{sec:powering-emission}.

\subsection{Formation and Magnetic Topology}\label{sec:field-formation}

\begin{figure*}
    \centering
    \includegraphics[width=\linewidth]{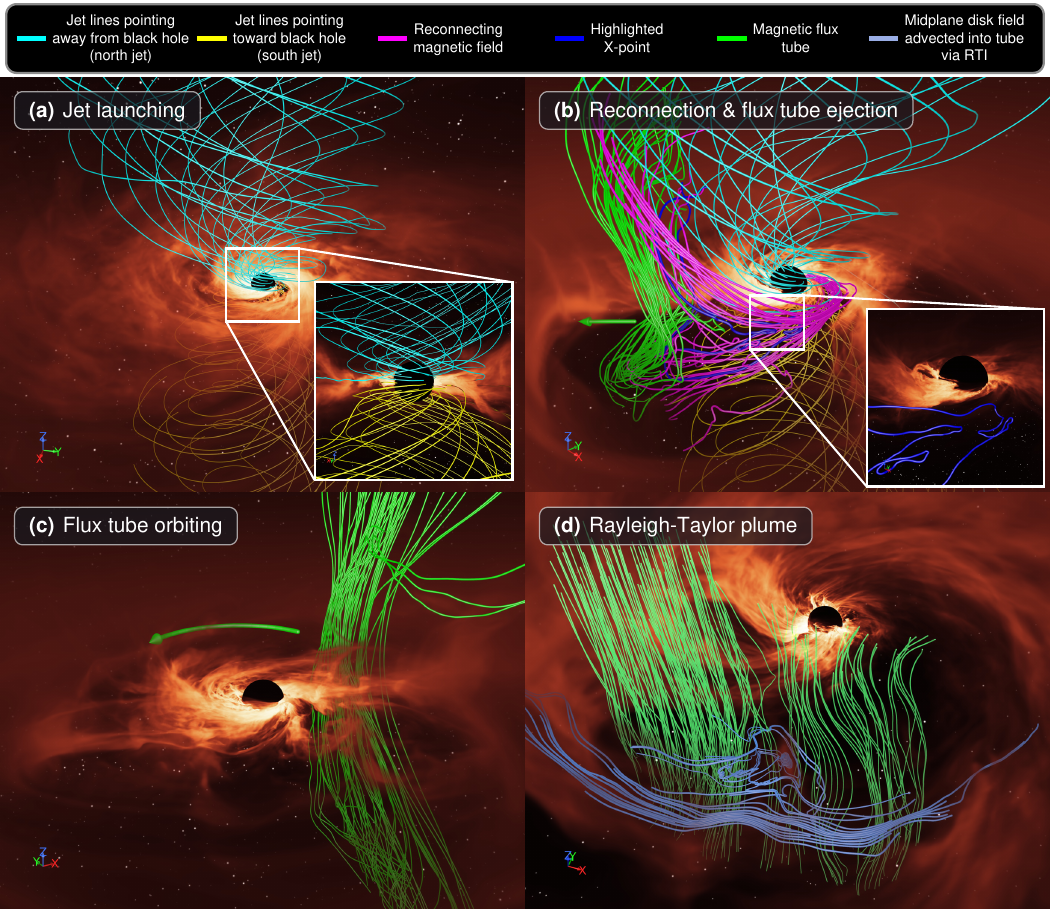}
    \caption{Three-dimensional renderings from the prograde torus simulation showing the formation of a magnetic flux tube and its interaction with the surrounding disk, with the background volume rendering showing a proxy for the bremsstrahlung emissivity, $\rho^{3/2}p^{1/2}$. This scaling was chosen because its strong weighting toward high density makes the disk appear bright and the evacuated flux tube and jet appear dark. It serves only to visualize the accretion disk, and does not represent the observed emission of Sgr~A*, which is dominated by synchrotron radiation. The star field behind each rendering is added for visual depth and is not part of the simulation. \textbf{(a)} Poloidal field accreted from the surrounding disk forms the jet, whose field lines point away from the black hole in the north (cyan) and toward it in the south (yellow), meeting near the equatorial plane with opposite orientations (inset). \textbf{(b)} These field lines reconnect (magenta) into a new topology (green), with the inset highlighting an X-point of a single reconnecting pair (blue). \textbf{(c)} The reconnected field lines form a coherent flux tube that orbits with the accretion flow (green arrow). \textbf{(d)} The interface between the flux tube (green) and the disk is Rayleigh--Taylor unstable, which results in advecting midplane disk field (light blue) into the tube.}
    \label{fig:render}
\end{figure*}

Figure~\ref{fig:render} shows the life cycle of a flux tube through the topology of its magnetic field. The tube originates in the equatorial current sheet, where the oppositely directed fields of the northern and southern jets meet and reconnect (panels~a and~b). This reconnection is localized in azimuth rather than axisymmetric about the black hole \citep{Ripperda2022}, which allows a single, spatially discrete flux tube to form. Plasma energized at X-points along the current sheet is dragged away with the reconnected field, which forms a coherent vertical bundle. This bundle is launched rapidly outward into the accretion flow, where its interaction with the disk imparts angular momentum, causing it to circularize and orbit (panel~c). We examine this formation, radial migration, and circularization sequence through the radial force balance in Section~\ref{sec:force-balance}. The interface between the tube and the disk is Rayleigh--Taylor unstable throughout this evolution, and plumes of disk plasma carry toroidal disk field into the tube (panel~d). We return to this instability and the reconnection it drives in Section~\ref{sec:RTI}.

\subsection{Internal Structure and Plasma Properties}\label{sec:tube-quantities}

\begin{figure*}
    \centering    \includegraphics[width=\linewidth]{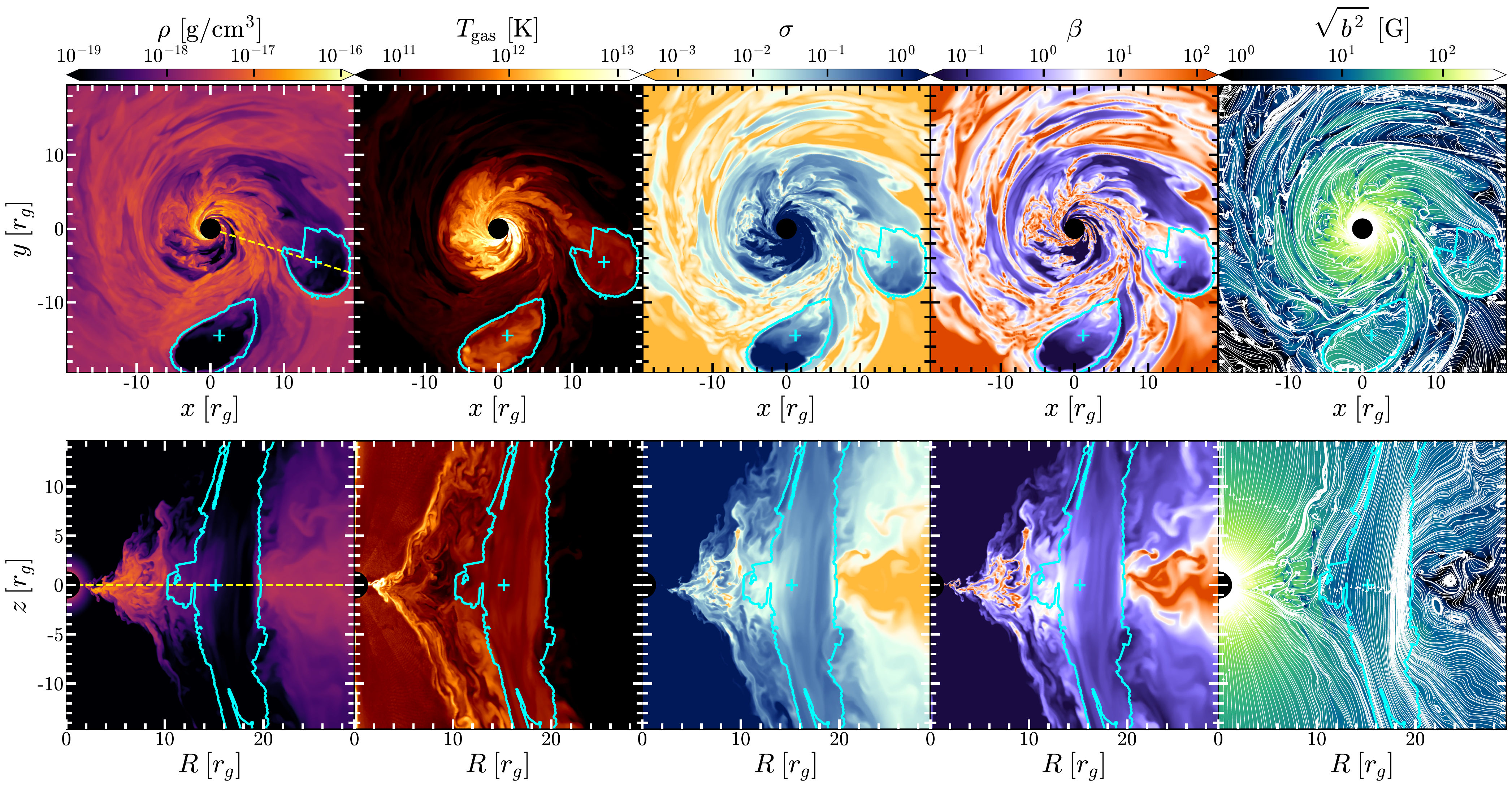}
    \caption{Equatorial (first row) and meridional (second row) slices of a simulation snapshot showing the density, temperature, magnetization, plasma $\beta$, and absolute magnetic field values. Identified flux tubes are outlined in cyan, with a + marker depicting their respective geometric centres in the midplane. The yellow dashed line in the first column denotes which meridional slice is shown in the second row, directly slicing through the lower flux tube in the midplane plots. Magnetic field lines are overplotted in white in the last column.}
    \label{fig:tube-properties-2D}
\end{figure*}

\begin{figure}
    \centering    \includegraphics[width=\columnwidth]{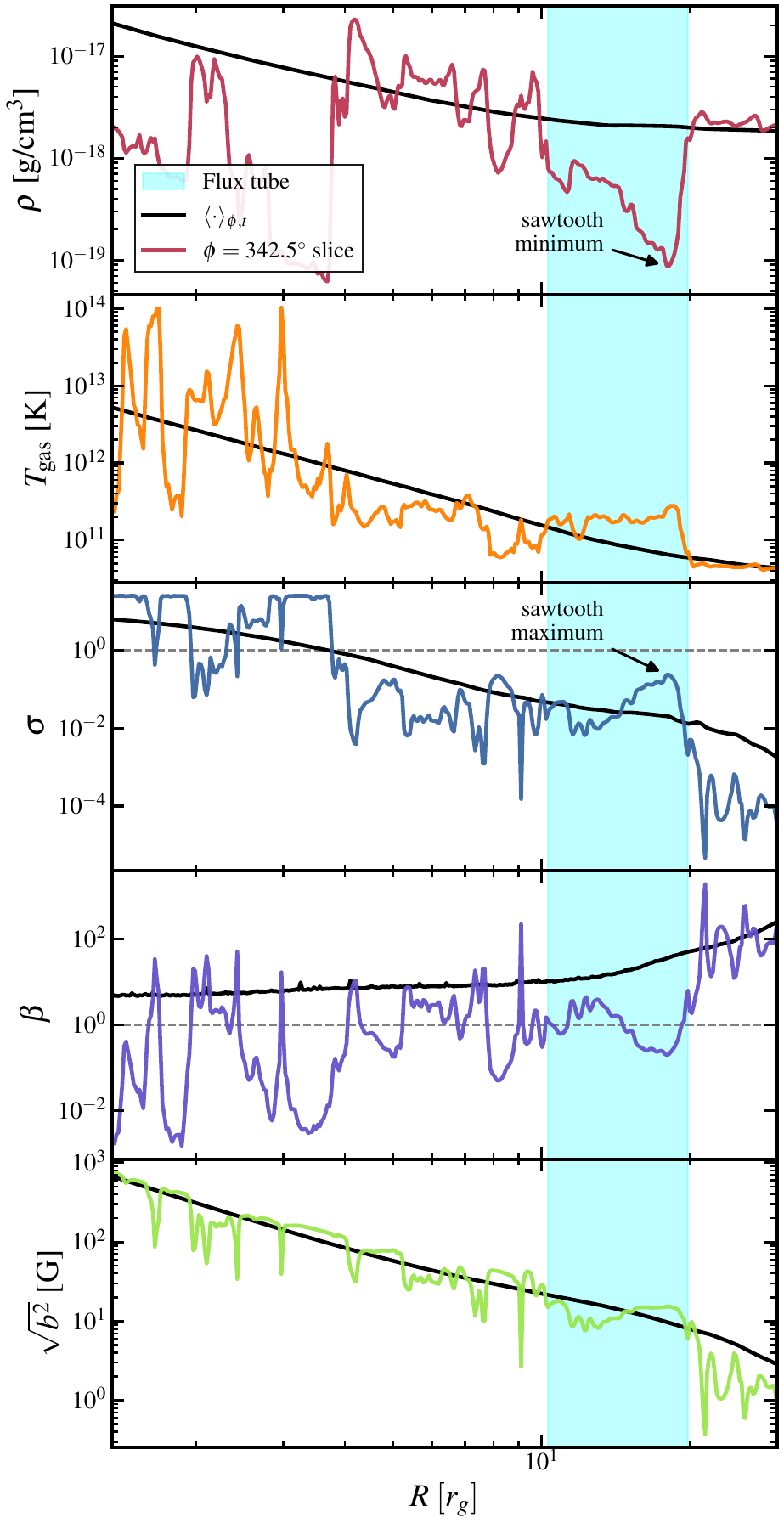}
    \caption{Radial structure of a representative flux tube, showing (from top to bottom) density, gas temperature, magnetization, plasma $\beta$, and magnetic field strength in the midplane along the yellow $\phi = 342.5^\circ$ line shown in Figure~\ref{fig:tube-properties-2D} (coloured curves), compared against the azimuthally and time-averaged profile $\langle\cdot\rangle_{\phi,t}$ (black curves). The tube's radial extent, identified via our tube finding algorithm (Appendix~\ref{app:tube-finder}), is shaded in cyan. Horizontal dashed lines mark $\sigma=1$ and $\beta=1$ for reference.}
    \label{fig:tube-properties-1D}
\end{figure}

Figure~\ref{fig:tube-properties-2D} shows equatorial and meridional slices through two tubes in a single snapshot, scaled to Sgr~A* (Section~\ref{sec:numerical-setup}). The tubes have densities of order $10^{-19}$~g/cm$^3$, gas temperatures $T=m_p p/(k_B\rho)$ of $\sim10^{12}$~K, and magnetic field strengths of a few tens of Gauss, so that the magnetization, $\sigma=b^2/(4\pi\rho c^2)$, and the plasma $\beta=8\pi p/b^2$ are both $\sim0.1$--$1$. We note that for a fully ionized hydrogen plasma, $T$ defined in this way is the sum of the ion and electron temperatures, $T = T_i + T_e$, since both species contribute to the gas pressure. These values give an order-of-magnitude sense of the conditions inside a tube, which is far from uniform. To quantify this structure, we extract a one-dimensional midplane cut through the lower tube, along the yellow dashed line, and compare it in Figure~\ref{fig:tube-properties-1D} against the disk profile $\langle\cdot\rangle_{\phi,t}$, obtained by averaging each snapshot in azimuth and then over the latter half of the simulation, once the accretion rate has reached a quasi-steady state.

The magnetic field strength $\sqrt{b^2}$ (fifth panel) remains roughly constant across the tube's radial extent, whereas the disk's profile $\langle\sqrt{b^2}\rangle_{\phi,t}$ declines over the same range. The tube's field strength is therefore effectively decoupled from the background radial decay of the disk field. The gas temperature (second panel) behaves similarly, staying close to the local mean and roughly flat across the tube while remaining elevated relative to the surrounding disk.

The density, magnetization, and plasma $\beta$ (first, third, and fourth panels), by contrast, all trace out a pronounced sawtooth-like profile across the tube, with the most extreme departures from the disk's mean at the tube's outer edge, where the density is lowest, the magnetization peaks, and $\beta$ reaches its minimum. Since $\sqrt{b^2}$ stays approximately constant across the tube while $\rho$ drops toward the outer edge, the rise in $\sigma$ (and corresponding fall in $\beta$) is driven primarily by the density deficit rather than by any local enhancement of the field. The tube is therefore most strongly magnetized and most underdense at its outer edge, where it is most sharply distinguished from the surrounding disk.

Along a magnetic field line threading the tube (not shown), the tube's dense, weakly magnetized core spans $\Delta z\approx10\,r_g$ about the midplane, beyond which the density and plasma $\beta$ fall and the magnetization rises. The tube is therefore not confined to the midplane, and is capped at either end by the jet, to which it remains magnetically connected \citep{Nalewajko2026}.

\subsection{Radial Force Balance}\label{sec:force-balance}

\begin{figure*}
    \centering    \includegraphics[width=0.89\linewidth]{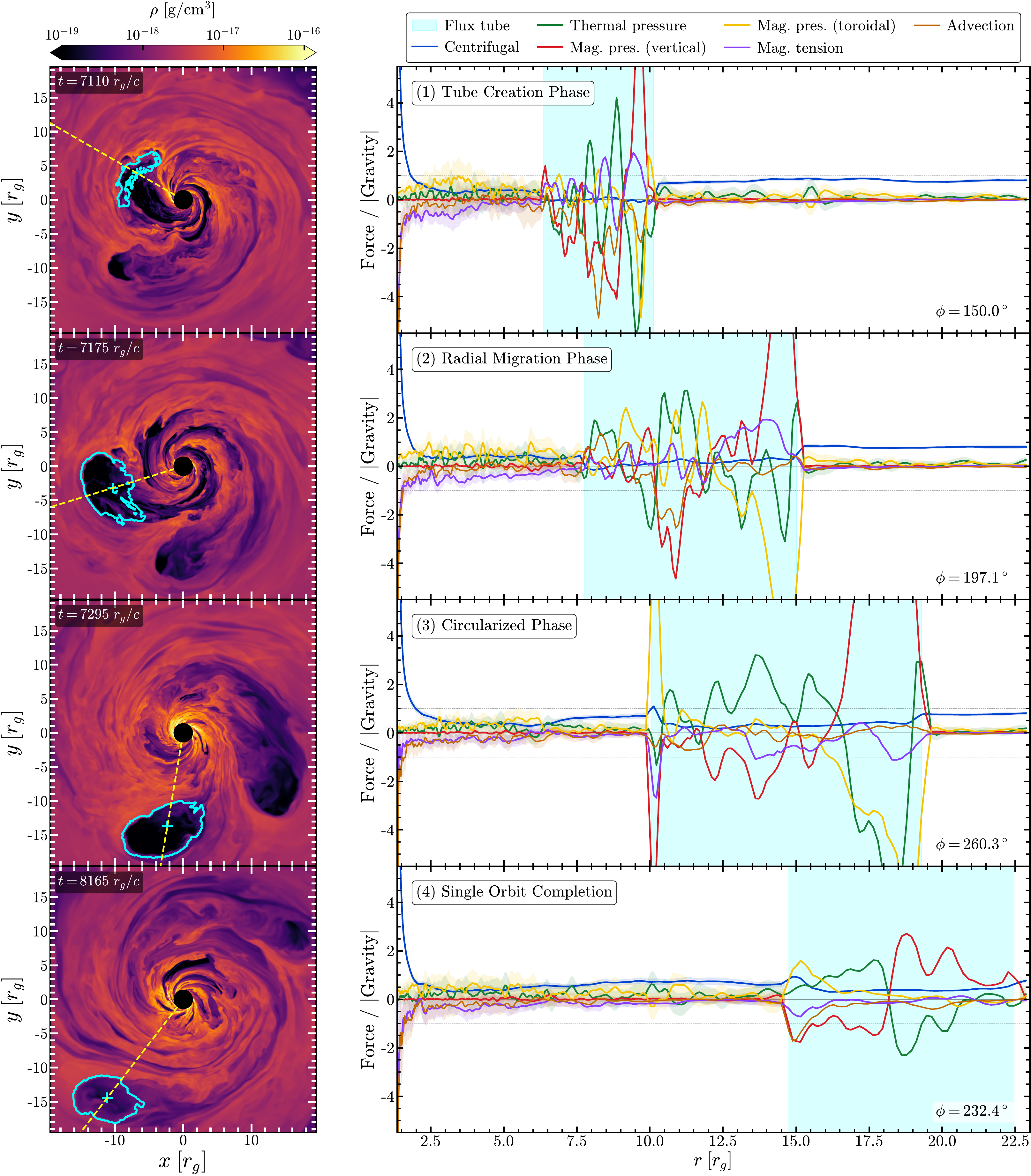}
    \caption{Evolution of a flux tube's radial force balance at four phases of its orbit, numbered 1 to 4 from top to bottom: formation, radial migration, circularization, and completion of a single orbit. \textbf{Left column:} midplane density maps at each phase, with the tracked tube outlined in cyan, its centre of mass marked with a $+$, and its centre-of-mass angle $\phi_{\rm COM}$ (reported in the lower right of the corresponding force panel) marked by the yellow dashed line. \textbf{Right column:} radial profiles of each force term, normalized by the magnitude of gravity and azimuthally averaged as described in Appendix~\ref{app:force-averaging}, with shaded bands showing the bootstrapped uncertainty from tube-free disk material. Positive values point radially outward. The advection term is shown as it appears on the left-hand side of Equation~(\ref{eq:full_force_balance}), so that it equals the net radial force per unit volume exerted by the other terms, i.e. the inertia of the plasma times its radial acceleration. All profiles are smoothed with a three-cell running mean in radius. The tube's radial extent at each phase is shaded in cyan, and horizontal dashed lines mark $\pm1$.}
    \label{fig:force-balance}
\end{figure*}

The radial force balance shows how the tube's motion evolves from radial migration to a settled, sub-Keplerian orbit, and what confines it against the surrounding disk. We compute the radial forces acting along cuts through the disk midplane that penetrate the tube at four representative phases of its life cycle: (1) formation, (2) radial migration, (3) circularization, and (4) completion of a single orbit. In the right column of Figure~\ref{fig:force-balance} we plot the centrifugal, advection, thermal pressure, vertical and toroidal magnetic pressure, and magnetic tension forces, as defined in Appendix~\ref{app:momentum-derivation}, normalized by the magnitude of gravity.

For each phase, the solid coloured lines show the azimuthally averaged radial force profile, computed separately for tube and disk material (Appendix~\ref{app:force-averaging}). The shaded bands show the scatter expected outside the tube when sampling as few azimuthal slices as contribute inside it. Features inside the tube that stand clearly above them are robust signals of the tube's distinct force environment rather than artifacts of the reduced sampling.

\paragraph{Centrifugal term.} Across all four panels, the centrifugal term approaches (but never exceeds) unity at large radii, where all other terms become negligible, consistent with a near-Keplerian disk far from the black hole. Inside the tube, however, the centrifugal term is consistently suppressed below unity, indicating sub-Keplerian orbital motion of the tube material throughout its entire life cycle.

\paragraph{Advection term.} The advection term, $w^{\star}u^{\nu}\partial_{\nu}u^{r}$, is the inertia of plasma that is moving radially. It vanishes for material on a steady circular orbit, where $u^r=0$, and therefore traces the tube's radial motion directly. In phases 1 and 2 we see pronounced negative spikes inside the tube, which correspond to a net inward force on the plasma. Since the tube material is moving outward on average at these phases, this indicates that the plasma driven outward by the reconnection event is decelerating as it crosses the tube. By phase 3 the advection term has become negligible throughout the tube interior, confirming that the tube has circularized and its radial motion has largely ceased. A slight residual negative feature persists in phase 4, suggesting that even after a full orbit the tube retains some weak radial oscillation and has not perfectly settled into a circular orbit.

\paragraph{Pressure and tension terms.} Within the tube, the magnetic and thermal pressure terms dominate and are most cleanly interpreted at its outer boundary. We split the magnetic pressure into vertical and in-plane field contributions, referring to the latter as toroidal since it is dominated by the toroidal field. This split reveals a characteristic profile that is consistent across all phases. From the inner boundary of the tube, closest to the black hole, to its outer boundary, the thermal pressure and toroidal magnetic pressure initially increase before undergoing a sharp sign reversal at the outer boundary, while the vertical magnetic pressure
shows the opposite behaviour, going sharply negative at the inner boundary before reversing to strongly positive at the outer boundary. Together, these profiles indicate a structure supported internally by its vertical magnetic field and squeezed from outside by the toroidally dominated disk field and its thermal pressure.

The anti-correlation between the thermal and vertical magnetic
pressure forces points to a quasi-steady pressure balance between the two terms. The tube's internal magnetic field is approximately uniform radially while the disk field declines (Section~\ref{sec:tube-quantities}), so the sharpest gradients build up at the outer boundary. There, the magnetic pressure force is driven upward, and the thermal pressure must decrease to maintain equilibrium. This is the mechanism behind the sawtooth density and magnetization profiles seen in Figure~\ref{fig:tube-properties-1D}, and why the outer edge of the tube is its most strongly magnetized and most evacuated part. This density inversion is also what makes the outer edge unstable to the Rayleigh--Taylor instability (Section~\ref{sec:RTI}), since the effective gravity points inward for sub-Keplerian rotation and the denser disk plasma therefore rests on the lighter tube, held up by its magnetic pressure. The magnetic tension term shows a modest evolution across phases that is consistent with changes in the field line geometry at the tube boundary as the tube transitions from active migration to a settled orbit.

\paragraph{Evolution across phases.} Phase 1 stands apart from the later three in that the force profiles inside the tube are far more disordered throughout, with large-amplitude oscillations that follow the boundary-concentrated patterns of phases 2 and 3 less cleanly. This indicates that plasma is still being launched by the equatorial reconnection layer into the forming tube, so that its field lines are still reorganizing after the reconnection and the tube has not yet developed a coherent internal structure.

The last notable trend is the substantial decrease in overall force amplitude between the first three phases and the fourth. After a full orbit the tube has mixed significantly with the surrounding disk material, as discussed in Section~\ref{sec:Evolution-of-plasma-properties}, and the gradients between its internal properties and those of the disk have been eroded. The forces acting on the tube weaken accordingly as it progressively approaches the density, temperature, and magnetization of the surrounding medium.

\section{Time Evolution of Tubes}\label{sec:Time-Evolution}

The preceding section characterized flux tubes at individual snapshots, but each tube forms, migrates, circularizes, and eventually partially mixes back into the disk. Our tube finder cannot follow this evolution on its own, since it identifies tubes independently at each output. We therefore identify each tube by eye at a handful of anchor outputs, including the start and end of its life, and link its position across the intervening outputs by nearest centroid, yielding a continuous record of its position and plasma properties. Our data are output at a cadence of $5\,r_g/c$ to minimize tube motion between outputs.

\subsection{Orbital Kinematics}\label{sec:orbital-kinematics}
\begin{figure*}
    \centering    \includegraphics[width=1.\linewidth]{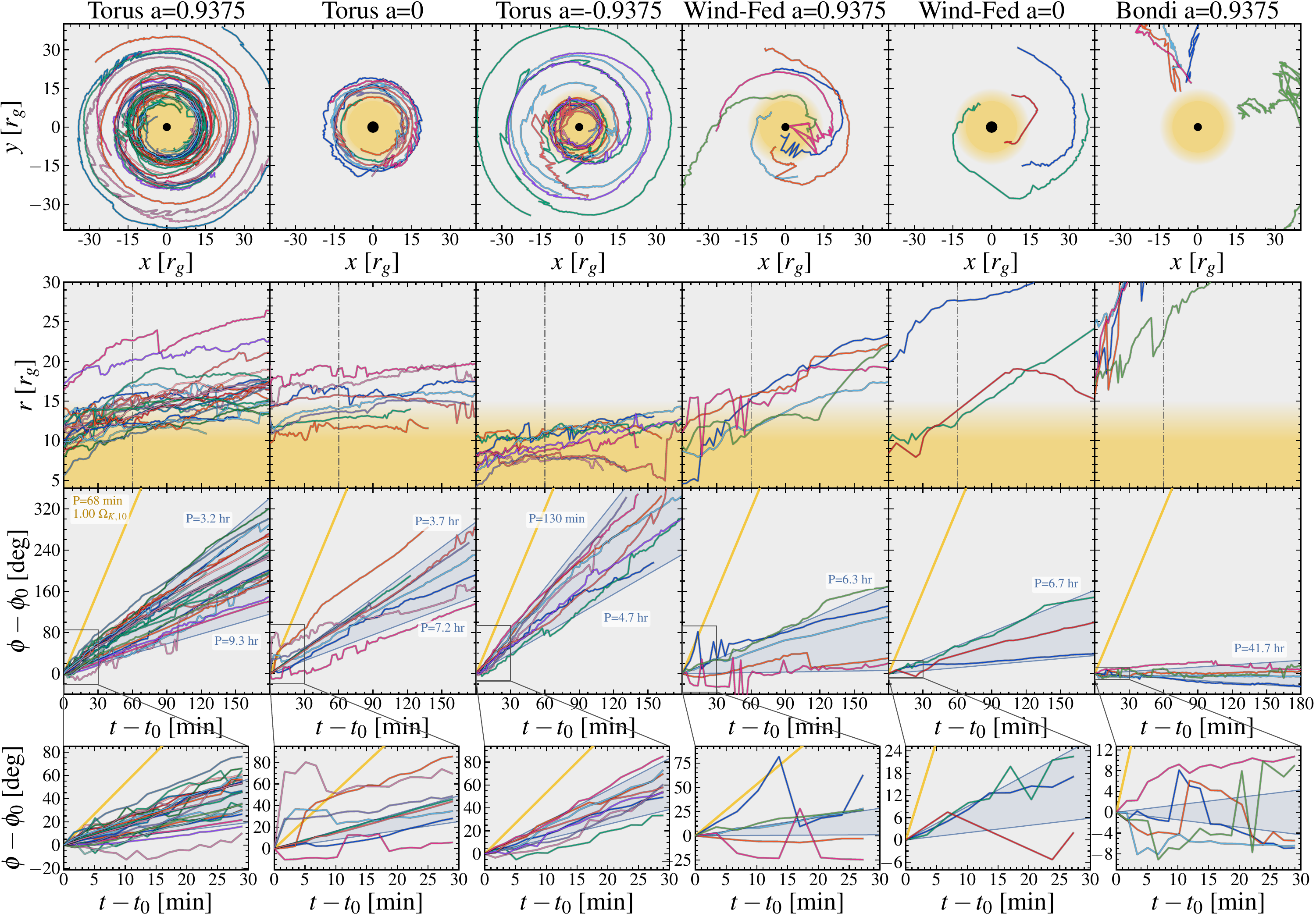}
    \caption{Orbital kinematics of tracked flux tubes. Columns correspond to the six simulations, labelled by initial condition and black hole spin $a$. Each coloured line follows one tracked tube through the four rows of its column, with colours not matched between columns. \textbf{Top row:} trajectory of the tube centroid in the equatorial plane, with the event horizon in black. The gold shading marks the flare zone, the flare-radius range inferred from NIR astrometry and sub-mm polarimetry (Section~\ref{sec:orbital-kinematics}), uniform inside $10\,r_g$ and fading out to $15\,r_g$, roughly the $3\sigma$ upper bound of the reported radii. \textbf{Second row:} radial coordinate of each tube versus time since it was first identified, $t_0$, with the dash-dotted line marking $60$~min, comparable to the duration of the GRAVITY flares. \textbf{Third row:} azimuthal angle relative to each tube's initial position, measured in the sense of the disk's rotation. The thick gold line shows Keplerian rotation at $r=10\,r_g$, $\Omega_{K,10}$ ($P_{K,10}\approx68$~min, labelled in the leftmost panel), and the blue wedge brackets the range of azimuthal rates spanned by the tubes, with its edges annotated by the corresponding orbital period $P$. Lower limits are omitted for the wind-fed and Bondi cases, which approach pure radial motion. \textbf{Bottom row:} the first 30 minutes of the third row, with each panel scaled independently.
}
\label{fig:orbital_kinematics}
\end{figure*}

Figure~\ref{fig:orbital_kinematics} presents
the kinematics of every tracked tube by plotting the trajectory of its equatorial centroid (top row), as well as the centroid's radial (second row) and azimuthal (third row) evolution, with the bottom row magnifying the first 30 minutes to focus on timescales comparable to a flare. To compare these trajectories against the orbital constraints from observations, we overlay a gold band marking the radial range at which the flares are inferred to be powered, which near-infrared and submillimetre astrometry and polarimetry
place at $9$--$11\,r_g$, with uncertainties of order $2\,r_g$
\citep{Gravity2018, Wielgus2022, Gravity2023}. We refer to this radial range, which extends to $r\approx15\,r_g$ once the uncertainties are included, as the flare zone. These radii follow from assuming Keplerian motion, which is not itself measured. What is measured is the duration of a flare, of about an hour, over which \citet{Gravity2018} observed the centroid to complete roughly one loop. If every flare corresponds to one such orbit, the robust constraint on the tubes is therefore an orbital period of about an hour, rather than a Keplerian speed or radius.

The number of tubes in each panel reflects how many flux eruptions we sample rather than an intrinsic flare frequency, about which we make no claims. The prograde torus case ($a = 0.9375$) contains the most tubes because we ran that simulation three times and include the tubes from all three statistically identical realizations, while the Bondi and wind-fed cases take longer to reach the MAD state and thus spend less time in it. Every simulation except the Bondi cases produces tubes that originate within the shaded region and remain there for a non-negligible amount of time. Without angular momentum, the Bondi tubes are ejected radially through the laminar inflow and never circularize \citep{Galishnikova2025}. The non-spinning Bondi simulation produced only a handful of tubes, which were further distorted by this inflow, and we exclude it from the analysis that follows. In the torus cases, where the angular momentum is largest, some tubes complete more than three orbits as they spiral outward, beginning inside the gold region and ending their lives beyond $30\,r_g$. They are eventually disrupted by instabilities, merge with other tubes (including freshly launched ones that are ejected into them), or diffuse numerically as the grid resolution decreases with radius. This diffusion is faster in the lower-resolution wind-fed simulations, whose tubes mix with the disk before completing a single orbit. This is a numerical rather than physical effect, as a higher resolution reduces diffusion and lengthens the lifetime of the tubes well beyond one orbit in flows with sufficient angular momentum, longer than found in earlier, lower-resolution MAD simulations \citep{Porth2021}.

To distinguish the behaviour of the different simulations more clearly, we plot the radial coordinate (second row) and azimuthal angle (third row) of each tube over its first $150$~minutes, measured relative to the time $t_0$ and azimuth $\phi_0$ at which it was first identified. The radial tracks confirm a systematic trend of steeper outward migration in the wind-fed and Bondi cases than in the torus cases, indicating that tubes migrate outward faster in accretion flows with lower angular momentum and therefore leave the flare zone sooner. In the torus simulations, there is also a clear spin dependence in the initial ejection radius. The first three columns in the second row show that all tubes in the retrograde case are launched within the shaded flare zone, whereas this is only true for some of the prograde tubes. Since the retrograde tubes originate closer to the black hole, they also remain within the flare zone longer than tubes in the other cases. The Schwarzschild torus case is further distinguished by tubes confined to a much narrower radial range than elsewhere. These tubes maintain a persistent connection to the black hole through the current sheet and never fully detach from it, which limits their outward migration.

The final component of a tube's trajectory is its orbital rate, shown through the azimuthal angle versus time in the third row of Figure~\ref{fig:orbital_kinematics}. The tracks are nearly straight, so that each tube maintains a nearly constant angular velocity throughout its life, and since the tubes simultaneously migrate outward (second row), their specific angular momentum cannot be conserved and instead must grow approximately as $r^2$. This suggests that angular momentum is continuously supplied to the tube, either through its interaction with the surrounding accretion flow or through its magnetic connection to the jet, which \citet{Nalewajko2026} show persists after ejection. To quantify the orbital rates, we bracket the azimuthal tracks in each panel with a blue wedge and annotate its edges with the corresponding orbital period. The wedge is shallow for the low-angular-momentum wind-fed flows and steep for the torus cases, while the Bondi cases show no tubes with coherent rotation at all, owing to their lack of angular momentum. Specifically, even the fastest wind-fed tubes orbit with periods of $\sim6$ hours, while the fastest tubes in the torus cases reach periods of $\sim2$--$4$ hours with orbital speeds that are still sub-Keplerian, in agreement with previous work \citep{Porth2021}. The disk itself rotates at only $\sim0.2$--$0.6$ of the Keplerian rate in the magnetically arrested state \citep{Chatterjee2022}, and \citet{Porth2021} found that flux tubes lag this rotation by a further factor of $\sim2$, so a tube can be spun up by the disk and still orbit more slowly than the plasma around it. The bottom row of Figure~\ref{fig:orbital_kinematics} zooms into the first $30$~minutes following ejection, over which we find that some tubes briefly attain or even exceed the Keplerian rate at $10\,r_g$, comparable to the orbital rate inferred by \citet{Gravity2018}, for the first $10$ to $15$~minutes before relaxing onto their slower circularized orbits. This fast phase coincides with the initial ejection, when the tube is launched at its peak velocity, and raises the possibility that the observed hot spots, with their inferred Keplerian orbits, correspond to tubes caught in this brief early stage rather than in their longer-lived, sub-Keplerian state.

An interesting result, however, is the dependence of the orbital speeds on the direction of the black hole spin relative to the angular momentum of the disk. The retrograde torus tubes orbit the fastest, with periods of $\approx2.2$--$4.7$ hours, compared with $\approx3.2$--$9.3$ and $\approx3.7$--$7.2$ hours for the prograde and Schwarzschild tubes respectively. This is counter-intuitive if one expects the black hole's spin to impart angular momentum directly onto the tube, since a retrograde spin would impart negative angular momentum relative to the disk and produce slower tubes. We find that two effects instead contribute: First, the retrograde tubes are launched at smaller radii (second row), where orbital rates are naturally higher. Second, the ejection geometry may specifically favour them. The reconnecting field lines inherit the twist of the jet, visible as the magenta lines in panel~(b) of Figure~\ref{fig:render}. In the prograde case this twist launches the tube against the disk's rotation, while in the retrograde case the geometry reverses and the tube is launched directly along the direction of the disk's angular momentum. The tube is thus fired into a headwind when prograde and with a tailwind when retrograde, emerging with the greater net azimuthal velocity in the latter.

\subsection{Radial Expansion of Tubes}
\label{sec:tube_size}

The orbital kinematics above show that tubes migrate outward and circularize across all initial conditions and black hole spins, provided the accretion flow has nonzero angular momentum. We now turn to the evolution of the tube's size along this trajectory, since its volume directly regulates its density, magnetic field strength, and magnetization, which together set the energy reservoir available to power a flare.

The force balance analysis of Section~\ref{sec:force-balance} showed that a tube's interior is supported primarily by its own vertical magnetic pressure, while its outer boundary is confined by the thermal and toroidal magnetic pressure of the surrounding disk. We can therefore approximate the internal and external pressures as
\begin{equation}
\begin{aligned}
    P_{\rm int}(r) &\sim \frac{b_{z,\rm tube}^2(r)}{8\pi}, \\
    P_{\rm ext}(r) &\sim P_{\rm gas,disk}(r)
        + \frac{b_{\rm tor,disk}^2(r)}{8\pi},
\end{aligned}
\label{eq:p_balance}
\end{equation}
and, assuming quasi-equilibrium at the tube boundary, relate them as $P_{\rm int}(r) \approx P_{\rm ext}(r)$. Since both contributions to $P_{\rm ext}$ decrease with radius in the disk, as shown in Section~\ref{sec:tube-quantities} and Figure~\ref{fig:tube-properties-1D}, a tube migrating outward encounters a progressively weaker confining pressure. Maintaining pressure balance then requires a corresponding decrease in $P_{\rm int} \sim b_{z,\rm tube}^2$. If the tube's magnetic flux is approximately conserved during the migration, this decrease can only be achieved by the tube expanding until its internal pressure again matches the declining external pressure.

\begin{figure}
    \centering
    \includegraphics[width=\linewidth]{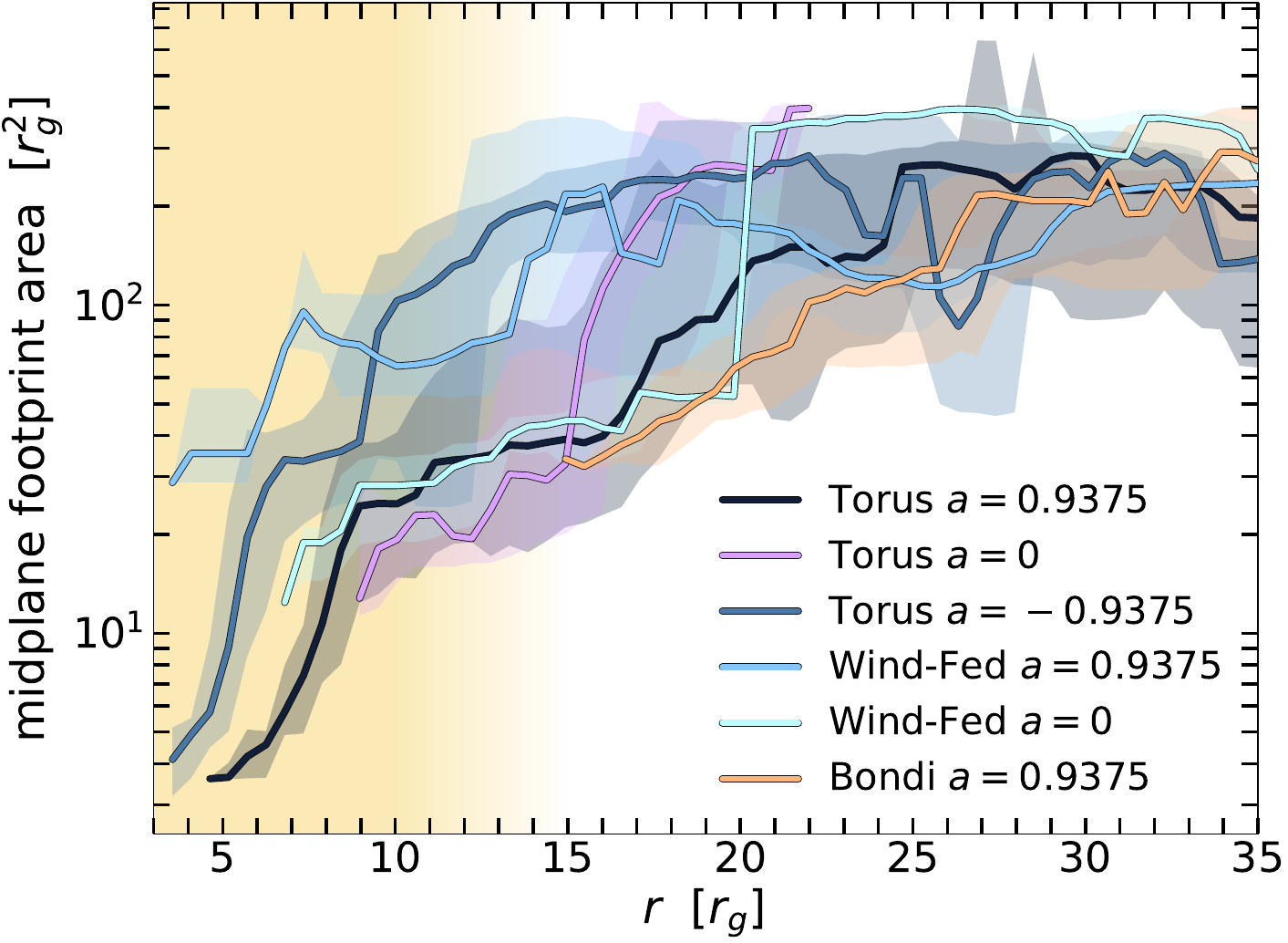}
    \caption{Midplane cross-sectional area of the tracked flux tubes as a function of radius in all six simulations. Solid lines show the running median of the pooled proper areas (Equation~\ref{eq:tube_area}) of every tracked tube in each simulation, and shaded bands the 16th--84th percentile range, indicating the tube-to-tube scatter. The gold shading marks the GRAVITY-inferred flare zone as in Figure~\ref{fig:orbital_kinematics}.}
    \label{fig:size_vs_radius}
\end{figure}

This is an idealized picture, as a flux tube is not maintained in strict equilibrium. Turbulence and instabilities gradually erode the tube's boundary and mix its contents with the surrounding disk. These processes make the size of an individual tube noisy, so we test whether the expansion described above emerges as a population-level trend. We take the size of a tube at a given time to be the proper area of its identified midplane footprint,
\begin{equation}
    A = \sum_i \sqrt{g_{rr,i}\, g_{\phi\phi,i} - g_{r\phi,i}^2}\;
    \Delta r_i\, \Delta\phi_i \, ,
    \label{eq:tube_area}
\end{equation}
summed over the cells comprising the tube at $\theta = \pi/2$, where $g_{rr}$, $g_{\phi\phi}$, and $g_{r\phi}$ are components of the metric evaluated at each cell, and $\Delta r_i$ and $\Delta\phi_i$ are the radial and azimuthal widths of cell $i$. The quantity under the square root is the determinant of the two-dimensional metric induced on the equatorial plane at constant coordinate time, so that each term in the sum is the proper area of cell $i$. For each simulation, we pool the areas of every tracked tube at every snapshot and compute a running median as a function of radius, using a sliding window of half-width $1.2\,r_g$ evaluated at $60$ evenly spaced radii between $3$ and $35\,r_g$, and also compute the 16th to 84th percentile range of the pooled samples in each window.

Figure~\ref{fig:size_vs_radius} shows a clear radial dependence of the tube area in every simulation. Tubes forming in the innermost accretion flow are launched with areas of order $10\,r_g^2$ and expand rapidly to $\sim100\,r_g^2$ by the outer edge of the flare zone. The Bondi tubes, which are first identified only beyond this region, follow the same trend from larger initial radii. The expansion continues until the areas plateau at a few hundred $r_g^2$ beyond $r \approx 25\,r_g$, where the erosion and mixing described above plausibly come to balance the outward expansion. This growth by more than an order of magnitude over the tubes' migration dilutes their internal magnetic field, which, as we show in Section~\ref{sec:Evolution-of-plasma-properties}, drives a steady decline in their magnetization. The most rapid expansion in a tube's first few $r_g$, however, is likely caused by additional material and flux being injected into the tube through the equatorial current sheet during the flux eruption.

\subsection{Evolution of Plasma Properties}\label{sec:Evolution-of-plasma-properties}

\begin{figure*}
    \centering
    \includegraphics[width=0.84\linewidth]{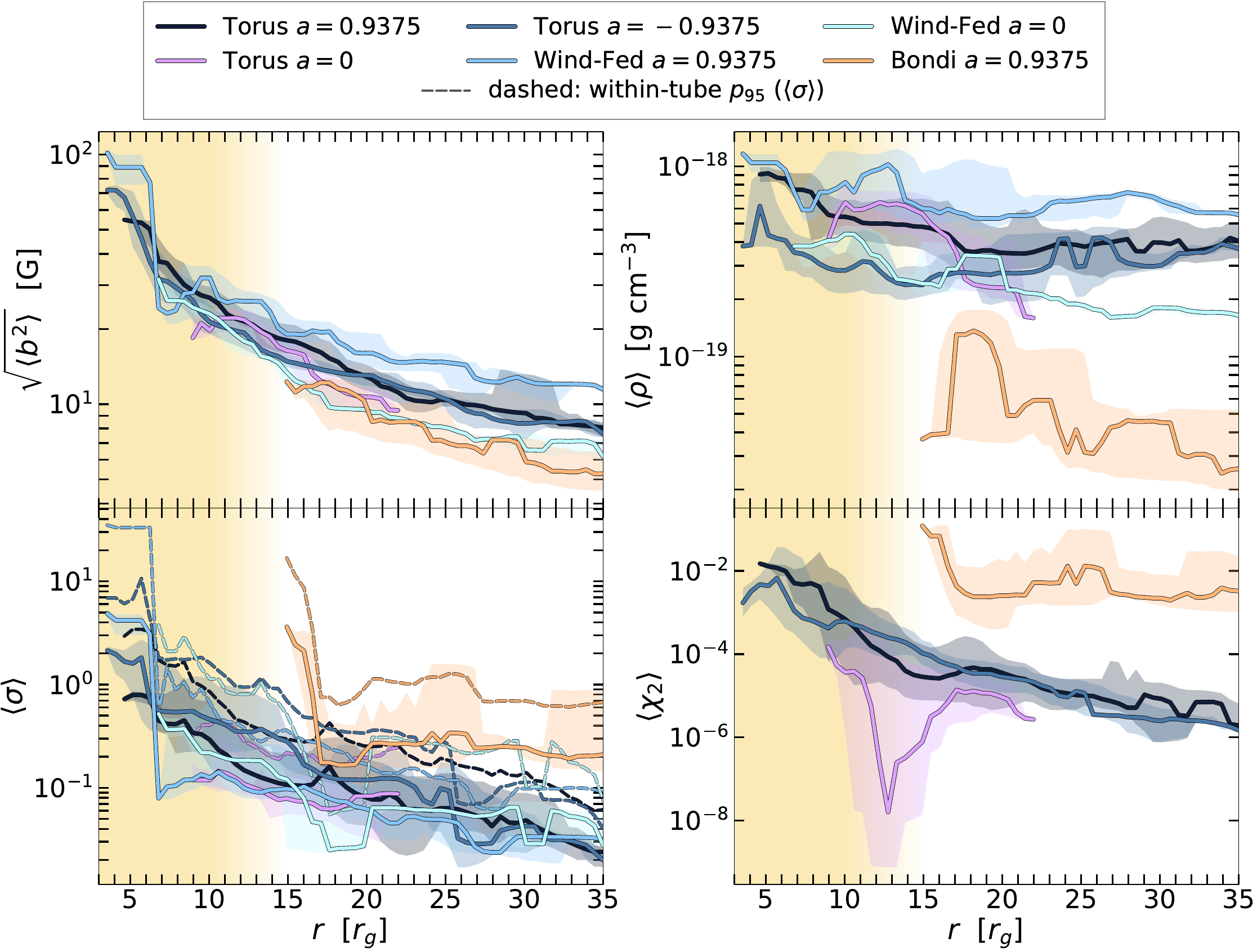}
    \caption{Core-averaged magnetic field strength (upper left), density (upper right), magnetization (lower left), and floor tracer (lower right) of tracked tubes versus radius. Solid lines show the running median over all tubes in each simulation and shaded bands the 16th--84th percentiles; dashed lines (lower left) show the running median of each tube's 95th-percentile $\sigma$. Wind-fed simulations are omitted from the tracer panel, as they did not track this quantity. Gold shading marks the GRAVITY-inferred flare zone as in Figure~\ref{fig:orbital_kinematics}.}
    \label{fig:plasma_properties_vs_radius}
\end{figure*}

We next track the mean and 95th percentile of each plasma property within the tube's core as it migrates outward, since these properties set the emission it can produce. We define the core as the central 20\% of the tube's polar extent, centred on the midplane, isolating the inner region of the tube and excluding the mixing regions between the tube and the jet boundary \citep{Nalewajko2026}, consistent with the vertical structure described in Section~\ref{sec:tube-quantities}. We pool all tubes from each simulation and compute a running median with radius over the same $1.2\,r_g$ half-width window, shading the 16th--84th percentiles to show tube-to-tube scatter. Figure~\ref{fig:plasma_properties_vs_radius} shows the resulting trends for the magnetic field strength, density, magnetization, and floor-tracer fraction.

The magnetic field strength follows the behaviour anticipated by the expansion argument of Section~\ref{sec:tube_size}. Tubes are launched with fields of roughly $60$--$100$~G, falling steadily to $\sim20$~G as they leave the flare zone at $15\,r_g$ and below $10$~G at the largest radii we track. Within the flare zone, these fields bracket the $40$--$70$~G inferred from JWST observations of the flares \citep{vonFellenberg2025, Yusef-Zadeh2025}. The density, by contrast, decreases only weakly across the same range and is close to flat beyond the flare zone. Expansion alone would drive a much steeper decline, so the near-flat profile indicates mass loading from mixing with the surrounding disk that offsets the dilution.

Together, these trends steadily reduce the magnetization. In every simulation, the mean $\sigma$ falls from near unity at launch to $\sim0.1$ by the outer edge of the flare zone. The core-averaged magnetization is not, however, the most relevant quantity for particle acceleration. Figure~\ref{fig:tube-properties-1D} showed that tubes have a sawtooth structure that concentrates the most magnetized and evacuated plasma at their boundary. To track this sub-population, we apply the same running median to each tube's 95th percentile of $\sigma$, shown as dashed curves in the lower left panel of Figure~\ref{fig:plasma_properties_vs_radius}. These cells begin at $\sigma\gtrsim10$ and leave the flare zone with $\sigma\approx0.3$--$1$. Tubes therefore sustain a reservoir of strongly magnetized plasma for considerably longer than their mean magnetization suggests, and it is this population, rather than the bulk of the tube, that is most relevant to the acceleration mechanisms of Sections~\ref{sec:RTI} and \ref{sec:turbulent-acceleration}.

The final panel provides independent evidence for the mixing inferred from the density trend. Our simulations evolve two passive tracers \citep{Porth2014,Praharaj2026}. The first, $\chi_1$, is initialized to unity in the initial gas, while the second, $\chi_2$, is initialized to zero and grows whenever the density floor adds mass, so that it records the fraction of local mass injected by flooring during the simulation. The floor is activated where $\sigma>25$ (Section~\ref{sec:numerical-setup}), which occurs predominantly in the low-density, highly magnetized funnel, so $\chi_2$ serves as an approximate proxy for material of jet origin, which is expected to be pair-dominated. Tubes are launched carrying a measurable fraction of this material, consistent with their formation from reconnecting jet field lines, after which $\chi_2$ declines by several orders of magnitude as disk material enters across the tube boundary. Together with the flat density profile, this confirms that tubes do not expand in isolation but continuously exchange material with the surrounding flow.

\section{Powering the Emission}
\label{sec:powering-emission}

For a given observed synchrotron frequency, the magnetic field strength inside the tubes sets the characteristic Lorentz factor of the particles powering the flares. An electron radiating synchrotron emission at the critical frequency $\nu_c \equiv \tfrac{3eB}{4 \pi m_e c} \gamma^2$ in a magnetic field $B$ has a Lorentz factor 
\begin{equation} 
\gamma \simeq \sqrt{\frac{4 \pi m_e c \nu_c}{3 e B}}
\label{eq:gamma_nu} 
\end{equation} 
so that for the tens of Gauss found in the tube region (Section~\ref{sec:Evolution-of-plasma-properties}), near-infrared emission at $2.2\,\mu$m requires $\gamma\approx 10^{3}$, and X-ray emission at a few keV requires $\gamma \approx10^{5}$ if the X-rays also come from synchrotron radiation \citep{DoddsEden2009,Ponti2017}. If the electrons and ions share the same temperature in our tubes, $T_e = T/2 \sim 5\times10^{11}$\,K (Section~\ref{sec:tube-quantities}), giving a dimensionless electron temperature of $\Theta_e=k_BT_e/m_ec^2\approx85$. This means that the X-ray-emitting electrons, with $\gamma\sim1200\,\Theta_e$, cannot be thermal, and a nonthermal population is required to explain the X-ray flares \citep{Scepi2022}. The NIR-emitting electrons, on the other hand, have energies of about ten $\Theta_e$, and GRMHD simulations with purely thermal electrons at comparable temperatures, $T_e\simeq10^{12}$\,K, have been shown to produce NIR flares during flux eruptions \citep{Dexter2020}. We note, however, that these thermal flares have flat or falling spectra, with $\nu L_\nu\propto\nu^{-1}$ to $\nu^{0.2}$ \citep{Dexter2020}, whereas bright flares are observed to rise as $\nu L_\nu\propto\nu^{0.3-0.5}$ across the mid- to near-infrared \citep{Hornstein2007,Ponti2017,GRAVITY2021,Michail2026}. Since optically thin synchrotron emission from a power-law electron distribution, $N(\gamma)\propto\gamma^{-p}$, has a spectrum $\nu L_\nu\propto\nu^{(3-p)/2}$, the observed slopes are consistent with a nonthermal population with $p\simeq2.0$--$2.4$. Nonthermal electrons are therefore required for the X-ray flares, and are likely responsible for the bright NIR flares as well. Since particle acceleration is not captured in MHD simulations, the rest of this section considers where these electrons could be accelerated.

\subsection{The Equatorial Current Sheet}
\label{sec:current-sheet}

A natural candidate for this acceleration is the macroscopic equatorial current sheet that forms each tube (Section~\ref{sec:field-formation}). Relativistic reconnection has been shown to be an efficient non-thermal accelerator \citep{Sironi2014, Guo2014, Werner2016}, and has even been used to explain TeV flares in the analogous current sheet around M87* \citep{Hakobyan2023}. We show below that the sheet cannot power the flares by itself. It does not survive for long enough (Section~\ref{sec:sheet-timescales}), and when the plasma flowing into it is supplied only by the low-density jet funnel, its emission has neither the luminosity nor the spectrum of the observed Sgr A* flares (Section~\ref{sec:bare-sheet}). In Section~\ref{sec:injection} we then consider whether reconnection occurring in mass-loaded plasma can instead inject the nonthermal electrons into the tubes.

\subsubsection{Timescale Constraints}
\label{sec:sheet-timescales}

Electrons accelerated in the sheet cool rapidly by synchrotron emission on a timescale
\begin{equation}
    t_{\rm cool}=\frac{6\pi m_ec}{\sigma_T\gamma B^2},
    \label{eq:synchrotron-cooling-time}
\end{equation}
where $\sigma_T$ is the Thomson cross-section. In the $\sim100$\,G field of the sheet (Section~\ref{sec:bare-sheet}), the NIR-emitting electrons ($\gamma\approx6\times10^{2}$) cool in $\approx2$\,min and the X-ray-emitting electrons ($\gamma\approx5\times10^{4}$) in $\approx2$\,s. Electrons in the tube cool somewhat more slowly, since tubes are launched with fields of $60$--$100$\,G (Section~\ref{sec:Evolution-of-plasma-properties}), and $t_{\rm cool}\propto B^{-3/2}$ at a fixed observed frequency (Equation~\ref{eq:gamma_nu}). Even at $60$\,G, however, the NIR-emitting electrons cool in $\approx5$\,min and the X-ray-emitting electrons in $\approx4$\,s. The emission of each population therefore fades within a cooling time once it stops being accelerated, whether in the sheet or in the tube. The equatorial current sheet itself persists for only $\sim30$\,min in MHD simulations, and may be a factor of $3$--$10$ shorter lived in a collisionless plasma, where reconnection proceeds faster \citep{Ripperda2022}. Flares, on the other hand, typically last $\approx50$\,min in both bands, and up to several hours \citep{vonFellenberg2023,Sumners2026}. The sheet is therefore too short lived to power the flares, and the electrons it deposits into the tubes cool too quickly to sustain the emission after it has disappeared. Both populations must therefore be replenished continuously for as long as their emission persists, through an acceleration channel other than the equatorial current sheet. Sections~\ref{sec:RTI} and \ref{sec:turbulent-acceleration} consider two mechanisms that could provide this acceleration at the tube boundary: reconnection driven by the magnetic Rayleigh--Taylor instability, and turbulence.

\subsubsection{Spectral Constraints}
\label{sec:bare-sheet}

Once an eruption has evacuated the inner magnetosphere, the sheet is fed only by the low-density plasma of the jet funnel, a configuration we refer to as the bare sheet. The fields on either side of it are antiparallel, so it reconnects with essentially zero guide field \citep{Ripperda2022}. Field lines threading the horizon rotate at $\Omega_F\simeq\Omega_H/2$, with $\Omega_H=ac/2r_+$ and $r_+=r_g(1+\sqrt{1-a^2})$ \citep{Blandford-Znajek1977}. A corotating plasma must therefore carry at least the Goldreich--Julian charge density to screen the electric field \citep{Goldreich1969}. This corresponds to a number density
\begin{equation}
    n_{\rm GJ}=\frac{\Omega_FB}{2\pi ce}\approx9.4\times10^{-3}\left(\frac{B}{100\,{\rm G}}\right)\ {\rm cm^{-3}}
    \label{eq:nGJ}
\end{equation}
for $a=0.9375$, evaluated near the event horizon. With the funnel density written as $n=\lambda n_{\rm GJ}$, where $\lambda$ is the pair multiplicity, the jet magnetization is
\begin{equation}
    \sigma=\frac{B^2}{4\pi\lambda n_{\rm GJ}m_ec^2}\approx1.0\times10^{11}\,\lambda^{-1}\left(\frac{B}{100\,{\rm G}}\right),
    \label{eq:sigma_bare}
\end{equation}
where we adopt the strength of the reconnecting jet field lines in our simulations, $B=100$~G, as a fiducial value and report all results with their scaling in $B$.

The multiplicity of the funnel near Sgr~A* is expected to be low. Pair drizzle, in which MeV photons from the accretion flow collide to produce pairs, falls short of the number density $n_{\rm GJ}$ by about five orders of magnitude in quiescence \citep{Moscibrodzka2011,Wong2021}, so the funnel must instead be filled by pair discharges in unscreened gaps. In a discharge, particles accelerated in the gap upscatter the soft photons of the accretion flow to gamma-ray energies, and these gamma rays collide with other soft photons to produce pairs. Whether a discharge produces enough pairs to screen the gap therefore depends on the optical depth the high energy photons experience, $\tau_0=n_s\sigma_Tr_g$, where $n_s$ is the number density of soft photons. For Sgr~A*, $\tau_0\sim8$, which is only a few times the minimum of $\tau_0\sim3$ needed for screening \citep{Yuan2025}. General-relativistic particle-in-cell (PIC) simulations of discharges, which assume idealized field geometries, find multiplicities from order unity to $\sim10$ \citep{Crinquand2020,Kisaka2020}. We therefore expect $\lambda\sim1$--$10$, and even the conservative bound $\lambda\lesssim10^{3}$ given in \citet{Ripperda2022} gives $\sigma\gtrsim10^{8}$. This greatly exceeds the radiation-reaction limit, set by the balance between acceleration by the reconnection electric field, $E_{\rm rec}=\eta_{\rm rec}B$, and synchrotron losses for a particle moving perpendicular to the field,
\begin{equation}
\gamma_{\rm rad}=\left(\frac{4\pi e\,\eta_{\rm rec}}{\sigma_TB}\right)^{1/2}\approx3.0\times10^{6}\left(\frac{B}{100\,{\rm G}}\right)^{-1/2}
\label{eq:gamma_rad}
\end{equation}
for $\eta_{\rm rec}=0.1$. Thus $\sigma/\gamma_{\rm rad}\approx3\times10^{4}\lambda^{-1}(B/100\,{\rm G})^{3/2}$, placing the sheet in the strongly radiative regime \citep{Uzdensky2011,Ripperda2022,Hakobyan2023}.

Particles at $\gamma_{\rm rad}$ radiate near the synchrotron burnoff energy, $\varepsilon_c=\frac{9}{4\alpha_F}\,\eta_{\rm rec}\,m_ec^2\approx16\,(\eta_{\rm rec}/0.1)$\,MeV, independent of the field strength \citep{Chernoglazov2023}. PIC simulations in this regime find that $\sim10$\% of the incoming Poynting flux is radiated, mostly at and above $\varepsilon_c$ \citep{Hakobyan2023,Chernoglazov2023}. For a sheet of radial extent $\ell\approx10\,r_g$ \citep{Ripperda2022} and azimuthal width $W\approx3\,r_g$, set by the typical footprint of our tubes at launch (Section~\ref{sec:tube_size}), the radiated luminosity is
\begin{equation}
    \begin{split}
    L_{\rm rad}&\sim0.1\,L_{\rm P}= 0.1\,(B^2/4\pi)\,\eta_{\rm rec}c\,2\ell W\\
    &\approx5\times10^{36}\left(\frac{B}{100\,{\rm G}}\right)^{2}\left(\frac{\eta_{\rm rec}}{0.1}\right)\left(\frac{\ell W}{30\,r_g^2}\right)\ {\rm erg\,s^{-1}}.
    \end{split}
    \label{eq:Lrad}
\end{equation}
The burnoff photons also collide with one another and load the sheet with pairs. For $L_{\rm rad}\sim(0.03$--$0.3)\,L_{\rm P}$, the pair-production rate of \citet{Hakobyan2023} exceeds the Goldreich--Julian inflow by one to three orders of magnitude, so the sheet loads itself to $\lambda\sim10$--$10^{3}$ for the funnel multiplicities estimated above, leaving $\sigma\sim10^{8}$--$10^{10}\gg\gamma_{\rm rad}$.

PIC simulations of reconnection in this regime find that pairs are accelerated efficiently at X-points, where the magnetic field is weaker and synchrotron losses are reduced, into a distribution that follows a hard power law \smr{below $\gamma_{\rm rad}$}, $dN/d\gamma\propto\gamma^{-1}$, and a steeper power law above it \smr{that} extends to $\gamma\sim\sigma$ \citep{Chernoglazov2023}. Pairs above $\gamma_{\rm rad}$ radiate in a reduced magnetic field, which limits their photon energies to a cutoff energy
\begin{equation}
    \varepsilon_{\rm cut}\approx\varepsilon_c\,\left(\frac{\sigma}{\gamma_{\rm rad}}\right)
    \label{eq:eps_cut}
\end{equation}
\citep{Chernoglazov2023}. The resulting spectrum rises as $\nu L_\nu\propto\nu$ up to a broad peak near the burnoff energy $\varepsilon_c$, remains roughly flat up to $\varepsilon_{\rm cut}$, and falls off exponentially beyond it. Equation~(\ref{eq:eps_cut}) has only been tested for $\sigma/\gamma_{\rm rad}\lesssim10$, but if it holds for the $\sigma/\gamma_{\rm rad}\sim30$--$3000$ of the pair-loaded sheet, then $\varepsilon_{\rm cut}\sim0.5$--$50$\,GeV.

The observed bands lie far below this peak. In the $\sim100$\,G field of the sheet, X-rays at 4\,keV and NIR emission at $2.2\,\mu$m are produced by pairs with $\gamma\approx5\times10^{4}$ and $\gamma\approx6\times10^{2}$ respectively, about two and four orders of magnitude below $\gamma_{\rm rad}$. Since these pairs radiate $\nu L_\nu\propto\nu$, the X-ray spectrum of the sheet rises steeply with frequency, whereas observed X-ray flares are flat or declining in $\nu L_\nu$ \citep{Ponti2017,Haggard2019}. We estimate the emission in the observed bands by approximating the spectrum of the sheet as
\begin{equation}
    \nu L_\nu\approx L_{\rm pk}\times
    \begin{cases}
        \varepsilon/\varepsilon_c, & \varepsilon<\varepsilon_c,\\
        e^{-\varepsilon/\varepsilon_{\rm cut}}, & \varepsilon>\varepsilon_c.
    \end{cases}
    \label{eq:bare_spectrum}
\end{equation}
Normalizing to the full $L_{\rm rad}$ gives $L_{\rm pk}\approx L_{\rm rad}/[0.4+\ln(\sigma/\gamma_{\rm rad})]\approx(0.1$--$0.3)\,L_{\rm rad}$, and Equation~(\ref{eq:Lrad}) then gives $\nu L_\nu(2.2\,\mu{\rm m})\approx(2$--$5)\times10^{28}$ and $\nu L_\nu(4\,{\rm keV})\approx(1.5$--$3)\times10^{32}$\,erg\,s$^{-1}$. The NIR emission falls more than five orders of magnitude short of the NIR flares ($\gtrsim10^{34}$\,erg\,s$^{-1}$), while the X-ray emission lies more than an order of magnitude below the faintest detected flares ($\sim4\times10^{33}$\,erg\,s$^{-1}$; \citealt{Sumners2026}). \citet{Crinquand2022} reached a similar conclusion for M87*, where the same scaling places the 230\,GHz emission of the bare sheet about seven orders of magnitude below the observed flux.

The bare sheet would therefore appear, at most, as a faint X-ray flare with a rising spectrum and no NIR counterpart, unlike observed X-ray flares, which are accompanied by NIR flares whenever simultaneous coverage exists \citep{Ponti2017,Boyce2019,Goldwurm2026}. This X-ray estimate is, however, uncertain by at least a factor of a few, since it scales as $B^2\ell W$ (Equation~\ref{eq:Lrad}) and assumes the fiducial field over the full sheet, whereas a field that weakens with radius would lower it. In axisymmetric simulations, the bare phase is also confined mainly to the late stages of each flux eruption \citep{Chow2026}, which would limit its duration. Finally, the reconnection outflows are ejected along the equatorial plane, so that their bulk motion may beam the emission away from high-latitude observers \citep{Solanki2025}. We are expected to be such observers if the black-hole spin is aligned with the flare orbits \citep{Gravity2023,Wielgus2022}. The bare phase is therefore likely too faint, and may be too brief, to stand out from the quiescent emission, which could explain why no hard X-ray events without NIR counterparts have been reported. In the 10--79\,keV band of \textit{NuSTAR}, Equation~(\ref{eq:bare_spectrum}) gives $L\approx(3$--$6)\times10^{33}$\,erg\,s$^{-1}$, which is only $\sim10$--$20$\% of the steady emission from within $30''$ of Sgr~A* in this band \citep{Zhang2017}. This steady emission comes mostly from a nearby pulsar wind nebula candidate and diffuse emission that \textit{NuSTAR} cannot separate from Sgr~A*, so greater sensitivity would not reveal the sheet. Detecting the bare phase would instead require a hard X-ray telescope with an angular resolution of a few arcseconds, as \textit{Chandra} achieves at lower energies, to separate Sgr~A* from these neighbouring sources.

Most of $L_{\rm rad}$ instead emerges between $\varepsilon_c$ and $\varepsilon_{\rm cut}$, at MeV to GeV energies. During the bare phase, Equation~(\ref{eq:bare_spectrum}) gives $\nu F_\nu\sim10^{-10}$\,erg\,cm$^{-2}$\,s$^{-1}$ in this range, yet over the $\lesssim30$\,min of an eruption the \textit{Fermi}-LAT would collect only a few photons above 100\,MeV. Averaged over an eruption duty cycle of $\sim5$\% \citep{Ripperda2022}, the sheet would contribute $\sim10$\% of the steady GeV emission from the Galactic Centre \citep{Abdollahi2020,Goldwurm2026}, so current data do not exclude it.

\subsection{Injection by Mass-Loaded Reconnection}
\label{sec:injection}

As discussed in Section~\ref{sec:bare-sheet}, the bare sheet is too faint in the NIR and X-ray bands because its magnetization far exceeds $\gamma_{\rm rad}$. This is different when the sheet reconnects plasma dense enough to be in the non-radiative regime, $\sigma_e<\gamma_{\rm rad}$, where the electrons are accelerated to typical Lorentz factors of $\gamma\sim\sigma_e$ and their emission moves from MeV energies down toward the X-ray and NIR bands as the magnetization falls. Using a passive tracer to separate disk material from numerically injected floor mass, \citet{Chow2026} recently showed that such plasma is available at the onset of each eruption in axisymmetric simulations, where early reconnection produces a baryon-rich plasmoid chain, and the plasma flowing into the sheet evolves from baryon rich to baryon poor over the course of the eruption. The sheet is therefore initially surrounded by disk material, which we refer to as the halo. The halo separates the sheet from the jet until it is expelled by the eruption. It appears to supply most of the plasma in the tubes. Our floor tracer gives typical values of $\chi_2\sim10^{-2}$ in tubes at ejection (Figure~\ref{fig:plasma_properties_vs_radius}), indicating that floor-injected material makes up only of order a percent of the tube mass, with the remainder being baryonic disk plasma. Since the floors inject more mass into the funnel than a physical pair plasma would carry, this is likely an upper limit on the fraction of jet origin. The halo allows the sheet to reconnect in baryon-loaded disk plasma with an ion magnetization $\sigma_i$ many orders of magnitude below the jet value of Equation~(\ref{eq:sigma_bare}). Since the rest-mass density of the electron--proton plasma in the disk and tubes is dominated by ions, the ion magnetization is reasonably represented by the cold magnetization in our GRMHD simulations, $\sigma=b^2/(4\pi\rho c^2)$, and we use the two interchangeably.

Reconnection in this phase proceeds in an electron--proton plasma, again with zero guide field. The electron magnetization is $\sigma_e=(m_p/m_e)\,\sigma_i\approx1.8\times10^{3}\,\sigma_i$, which remains below $\gamma_{\rm rad}$ for $\sigma_i\lesssim10^{3}$. Electrons are therefore readily accelerated to $\gamma\sim\sigma_e$, with synchrotron losses limiting only the most energetic electrons in the tail. For an electron--ion plasma with $\sigma_i=2$ and $B_g/B_0=1/8$, \citet{Sanchez-Maes_in_prep} find that the accelerated electrons follow a hard power law with $p\approx1$ up to $\gamma\sim\sigma_e$, followed by a steeper tail with $p\approx2.25$. The tail is produced by particles that continue to be accelerated beyond $\sigma_e$ in three dimensions \citep{Zhang2021,Chernoglazov2023}, with a cutoff that is set by the size of their simulation box \citep{Zhang2021}.

The sheet accelerates these electrons continuously, and they cool once they leave the acceleration sites. The NIR-emitting electrons, with $\gamma\approx6\times10^{2}$, survive for a few minutes, long enough to be carried into the forming flux tube. For an injection rate $Q(\gamma)\propto\gamma^{-p}$, the electron distribution $N(\gamma)$ in the tube evolves as
\begin{equation}
    \frac{\partial N}{\partial t}-\frac{\partial}{\partial\gamma}\left(\frac{\gamma N}{t_{\rm cool}}\right)=Q(\gamma),
    \label{eq:continuity}
\end{equation}
where $t_{\rm cool}\propto\gamma^{-1}$ is the synchrotron cooling time of Equation~(\ref{eq:synchrotron-cooling-time}). Since injection outlasts the particles cooling time, injection and cooling come into balance and the distribution reaches a steady state,
\begin{equation}
    N(\gamma)=\frac{t_{\rm cool}}{\gamma}\int_\gamma^\infty Q(\gamma')\,d\gamma'\propto\gamma^{-(p+1)},
    \label{eq:steady-state}
\end{equation}
in which the distribution is one power steeper than the injected one. The NIR-emitting electrons lie below the break, where they are injected with $p\approx1$. Cooling steepens this to $N\propto\gamma^{-2}$, consistent with the $p\simeq2.0$--$2.4$ inferred from the observed NIR spectra.

This argument does not apply to the X-ray-emitting electrons. With $\gamma\approx5\times10^{4}$ in the $\sim100$\,G field of the sheet (Section~\ref{sec:bare-sheet}), they cool in $\approx2$\,s and travel at most $c\,t_{\rm cool}\approx0.1\,r_g$. Only those accelerated within this distance of the tube reach it, and the rest radiate their energy within the sheet, with the spectrum with which they are accelerated. The photon index is then $\Gamma=(p+1)/2$, which gives $\Gamma\approx1.6$ for the $p\approx2.25$ of the tail and $\Gamma\approx1$ for the $p\approx1$ below the break. Both are harder than the $\Gamma\approx2$--$2.3$ of bright X-ray flares \citep{Ponti2017,Haggard2019}. Mass-loaded reconnection can therefore supply NIR-emitting electrons with the observed spectrum, but its X-ray emission is harder than observed.

This hard X-ray emission would be short lived, since the mass-loaded phase is brief. The plasma flowing into the sheet turns from baryon rich to baryon poor over the course of each eruption \citep{Chow2026}, so this phase ends before the eruption does, and the sheet itself persists for $\sim30$\,min at most, and likely a factor of $3$--$10$ less at the reconnection rate of a collisionless plasma (Section~\ref{sec:sheet-timescales}). 

This sequence also suggests how flares evolve. As disk material is squeezed away from the inner magnetosphere during an eruption, the upstream magnetization rises from that of the disk to the bare phase of Section~\ref{sec:bare-sheet}, in which most of the emission shifts to MeV to GeV energies. The halo is itself consumed by this process, as its electron--proton plasma flows into the sheet, where it is accelerated and carried by the exhaust into the forming flux tubes. Mass-loaded reconnection can therefore inject the NIR-emitting electrons with the spectrum required for the flares, but only for a fraction of the lifetime of the sheet. Once injection ends, these electrons cool within minutes in the NIR and within seconds in X-rays (Equation~\ref{eq:synchrotron-cooling-time}), so a flare that outlasts the eruption requires further acceleration inside the tubes.

\subsection{RTI-Induced Reconnection}\label{sec:RTI}

\begin{figure*}
\centering
\includegraphics[width=\textwidth]{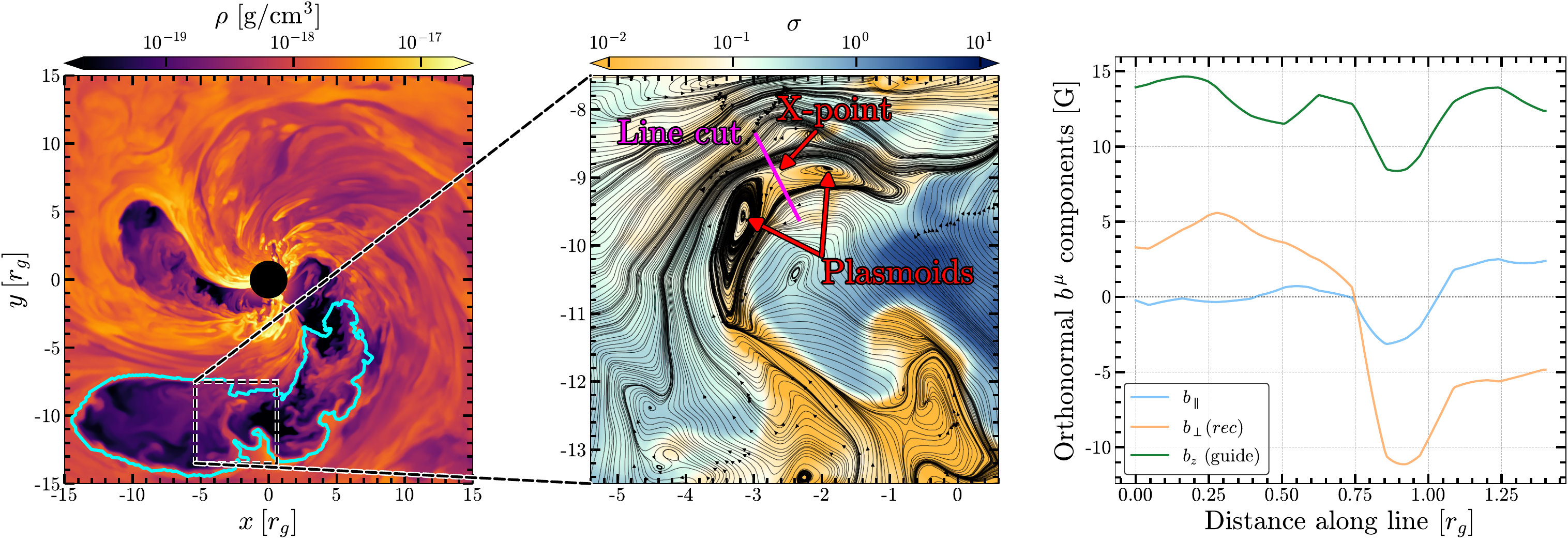}
\caption{Magnetic reconnection inside an RTI finger. \textbf{Left:} Equatorial density slice, with a flux tube outlined in cyan as in Figure~\ref{fig:tube-properties-2D} and the dashed box marking the region shown in the middle panel. \textbf{Middle:} Magnetization $\sigma$ in the boxed region, showing an RTI finger (dense in the left panel, low-$\sigma$ here) plunging through the tube's outer boundary. In-plane field lines (black) highlight the reconnection sites inside the finger, and red arrows mark two plasmoids and an X-point. \textbf{Right:} Orthonormal magnetic field components along the magenta line in the middle panel, which crosses a reconnecting X-point: parallel to the line ($b_\parallel$), perpendicular to it in the plane ($b_\perp$), and out of the plane ($b_z$). The guide-field ratio $\langle b_z \rangle / \langle |b_\perp| \rangle \approx 2.4$ averages $b_z$ over the full line and $|b_\perp|$ over its first and last 30\%.}
\label{fig:RTI_recon}
\end{figure*}

The contrast in plasma properties between the tubes and the surrounding flow (Section~\ref{sec:tube-quantities}) makes their outer edge susceptible to the magnetic Rayleigh--Taylor instability (RTI), as the effective gravity pushes the denser plasma of the accretion flow into the less dense tube plasma \citep{Ripperda2022,Zhdankin2023}. The instability appears as finger-like plumes that mix the two media, as shown in Figure~\ref{fig:RTI_recon}. This mixing contributes to loading the tubes with disk plasma and eroding them as they migrate outward (Sections~\ref{sec:force-balance} and \ref{sec:Evolution-of-plasma-properties}). If the disk magnetic field is primarily toroidal (as in, e.g., the torus cases), a plume plunging into the tube advects this field with it (Figure~\ref{fig:render}, panel~d), stretching and folding it into a narrow channel with the antiparallel configuration needed for reconnection. In this way, the RTI itself creates current sheets along the tube boundary. These reconnection sites can accelerate the electrons in the tube for as long as the RTI remains active, which is much longer than their cooling time \citep{Zhdankin2023}. Since RTI fingers form all along the outer boundary of the tube and at different scales, many such sites can be active at once, giving a large surface area over which to energize the tube plasma.

Figure~\ref{fig:RTI_recon} shows one such site, with the magenta line in the middle panel crossing its X-point. The in-plane field reverses across a thin layer inside the finger, where plasmoids form (red arrows), while the out-of-plane field supplied by the tube persists across the layer at more than twice the strength of the reconnecting component. A strong guide field of this kind is expected in general, since the reconnecting field is the disk toroidal field dragged in by the finger, while the guide field is the vertical field of the tube. The pressure balance of Equation~(\ref{eq:p_balance}) then sets their ratio,
\begin{equation}
    \frac{b_{z,\rm tube}^2}{8\pi}\approx P_{\rm gas,disk}+\frac{b_{\rm tor,disk}^2}{8\pi},
\end{equation}
so that
\begin{equation}
    \frac{b_{z,\rm tube}}{b_{\rm tor,disk}}\approx\sqrt{\beta_{\rm disk}+1},
    \label{eq:guide_ratio}
\end{equation}
where $\beta_{\rm disk}=8\pi P_{\rm gas,disk}/b_{\rm tor,disk}^2$. Reconnection inside RTI fingers therefore always proceeds with a guide field at least comparable to the reconnecting field, and the ratio of $\approx2.4$ measured in Figure~\ref{fig:RTI_recon} corresponds to $\beta_{\rm disk}\approx5$, consistent with Figure~\ref{fig:tube-properties-1D}.

Our global simulations do not resolve two aspects of this picture. First, the fingers thin as they grow until they reconnect, and neither the narrowest fingers nor the fastest-growing small-scale RTI modes are resolved. Second, we assume that the fingers become thin enough for the tube plasma on either side to take part in the reconnection and be accelerated by it, rather than only the disk material inside the finger. Before a finger has thinned, it can instead reconnect the disk field alone with little guide field, so that the guide field and upstream plasma of a given site may change as the finger evolves.

Reconnection at the tube boundary differs from that in the equatorial sheet (Sections~\ref{sec:bare-sheet} and \ref{sec:injection}) in both its guide field and magnetization. Without a guide field, electrons accelerated at X-points escape the flux ropes that form in the layer and are accelerated freely to $\gamma\gg\sigma_e$ (Section~\ref{sec:injection}). \citet{Sanchez-Maes_in_prep} show that a guide field comparable to the reconnecting field keeps the flux ropes coherent and traps most particles inside them, steepening the spectrum above $\gamma\sim\sigma_e$ to $p\approx3.5$. In their simulations the nonthermal tail still reaches $\gamma > \sigma_e$, extending to $\gamma\approx10\,\sigma_e$ for $B_g\approx B_0$, or $\gamma\sim10^{4}$ for $\sigma_i\sim1$ \citep[see also][]{Karavola2026}. As in the weak-guide-field case (Section~\ref{sec:injection}), these extents are likely set by the size of the simulation box \citep{Sanchez-Maes_in_prep}, although this has yet to be shown for stronger guide fields. In addition, whereas the equatorial sheet is fed by the disk material that initially surrounds it (the halo of Section~\ref{sec:injection}), or by the jet once this material is drained, these sites are fed by the tube plasma itself, whose mean magnetization of $\sim0.1$--$1$ (Figure~\ref{fig:plasma_properties_vs_radius}) lies far below the jet value. Since the magnetization sets the energy available per particle, this limits the energy reconnection can pump into the plasma.

This limit also provides a natural way for the emission to fade, since tubes lose magnetization as they migrate outward and expand (Figure~\ref{fig:plasma_properties_vs_radius}). For $B_g\approx B_0$, \citet{Sanchez-Maes_in_prep} find a NIR spectrum of $\nu L_\nu\propto\nu^{0.5}$, consistent with the observed flares (Section~\ref{sec:powering-emission}), from electrons accelerated at X-points to $\gamma\lesssim\sigma_e$, whereas electrons in the steep tail above the break radiate a spectrum that falls with frequency. RTI-induced reconnection can therefore reproduce the observed NIR spectrum only where the NIR-emitting electrons have $\gamma\lesssim\sigma_e$. From Equation~(\ref{eq:gamma_nu}), electrons that radiate at frequency $\nu_c$ satisfy this where the ion magnetization exceeds
\begin{equation}
    \sigma_{i,\rm req}=\frac{m_e}{m_p}\left(\frac{4\pi m_ec\,\nu_c}{3eB}\right)^{1/2}.
    \label{eq:sigma_ion_req}
\end{equation}
This requirement holds however far the tail extends above $\sigma_e$. For NIR emission at $\nu_c=10^{14}$\,Hz, it gives $\sigma_{i,\rm req}\approx0.3$--$0.6$ for the $\sim20$--$100$\,G fields of the tubes.

This requirement applies only to the plasma upstream of the reconnection sites, which is the most magnetized plasma in the tube since RTI fingers form at its outer boundary (Figure~\ref{fig:tube-properties-1D}). Although the mean magnetization is modest, the 95th percentile of $\sigma$ within each tube falls from $\sigma\gtrsim10$ near launch to $\approx0.3$--1 by the outer edge of the flare zone (Figure~\ref{fig:plasma_properties_vs_radius}), where it becomes comparable to $\sigma_{i,\rm req}$. The most magnetized plasma in the tubes can therefore keep the NIR-emitting electrons below the break across the flare zone, but not far beyond it. Where $\sigma_i<\sigma_{i,\rm req}$, the NIR-emitting electrons lie in the tail, which carries little energy since the energy per logarithmic interval of $\gamma$ falls as $\gamma^{-1.5}$ for $p\approx3.5$. We therefore expect the NIR emission of a tube to fade and soften once its magnetization falls below $\sigma_{i,\rm req}$, and not to end abruptly.

\begin{figure}
\centering
\includegraphics[width=\columnwidth]{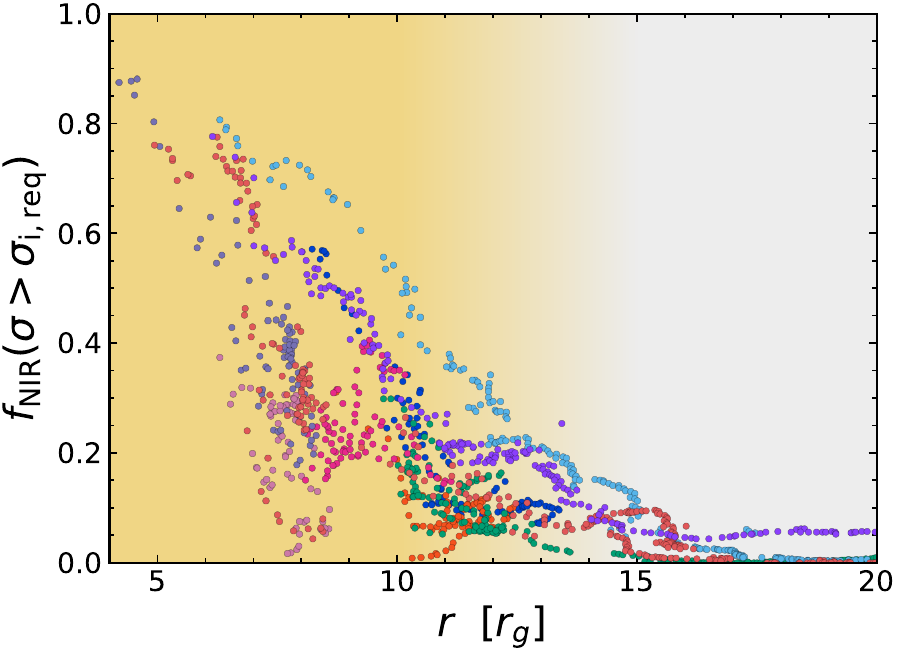}
\caption{Fraction of core cells with $\sigma_i>\sigma_{i,\rm req}$ for NIR emission (Equation~\ref{eq:sigma_ion_req}) versus radius in the retrograde torus simulation. Each colour shows a different tracked tube. Gold shading marks the GRAVITY-inferred flare zone as in Figure~\ref{fig:orbital_kinematics}.}
\label{fig:Recon_Fraction}
\end{figure}

We computed $f_{\rm NIR}$, the fraction of each tube's core cells (Section~\ref{sec:Evolution-of-plasma-properties}) with $\sigma_i>\sigma_{i,\rm req}$, for every tracked tube in the retrograde torus simulation (Figure~\ref{fig:Recon_Fraction}), using $\nu_c=10^{14}$\,Hz and the local field strength in each cell. Rather than locating where reconnection occurs, $f_{\rm NIR}$ measures how much of the tube remains capable of powering NIR emission. The fraction is highest at launch, where most of the core cells of the tubes launched closest to the black hole meet the requirement, and it falls as the tubes migrate outward. By $\sim10\,r_g$ it is well below its value at launch, with substantial scatter between tubes, and by the outer edge of the GRAVITY-inferred flare zone at $15\,r_g$ fewer than about one in ten core cells still meet the requirement in any tube. The capacity of the tubes to sustain NIR-emitting electrons through RTI-induced reconnection therefore declines across the flare zone, a trend set by the falling magnetization.

The X-ray-emitting electrons are not subject to the same requirement, since X-ray flares exhibit flat or declining spectra, with $\Gamma\approx2$--$2.3$ (Section~\ref{sec:injection}). Electrons below the break would therefore produce a spectrum that is too hard, implying that the X-ray emission must be produced by electrons in the high-energy tail. The relevant question is thus whether the tail extends to sufficiently high energies.

Producing emission at a few keV requires $\gamma\sim10^{5}$, whereas the break occurs at $\gamma\sim\sigma_e=(m_p/m_e)\,\sigma_i\approx1.8\times10^{3}\,\sigma_i$. The X-ray-emitting electrons therefore lie a factor of $\approx50/\sigma_i$ above the break. Near launch, where the 95th-percentile magnetization of the tubes is $\sigma\gtrsim10$ (Figure~\ref{fig:plasma_properties_vs_radius}), this factor is $\lesssim5$, within the $\approx10\,\sigma_e$ reached by the tail in the simulations of \citet{Sanchez-Maes_in_prep} for $B_g\approx B_0$. By the outer edge of the flare zone, however, the magnetization has fallen to $\approx0.3$--1, increasing the required separation to $\gtrsim50$. Whether the tail extends this far remains an open question. The maximum particle energies reached in existing kinetic simulations are likely limited by the box size. The tail may therefore extend to higher energies in the $\sim1\,r_g$-long layers of the fingers, although by how much depends on the guide field and has yet to be quantified. Moreover, the magnetization of the boundary cells may be underestimated because our density floor caps $\sigma$ at 25. RTI-induced reconnection therefore remains a viable mechanism for accelerating electrons to both NIR- and X-ray-emitting energies.

\subsection{Turbulent Acceleration}
\label{sec:turbulent-acceleration}
The same instability that creates reconnection sites along the tube boundary also mixes the tube with the surrounding disk, possibly driving turbulence strong enough to offer an additional acceleration channel.   Kinetic simulations of magnetically dominated turbulence produce extended nonthermal particle spectra \citep{Zhdankin2017,Comisso2018}, in which particles are first injected by reconnection in the intermittent current sheets of the cascade and then accelerated stochastically through repeated interactions with the turbulent fluctuations \citep{Comisso2018,Comisso2019}. Recent studies have shown that in the regime of high-amplitude turbulence, where the amplitude of the magnetic field fluctuations is comparable to or exceeds the background guide field ($\delta B/\bar{B} \gtrsim 1$), this acceleration is not limited to the energy at which the mean acceleration rate balances the synchrotron cooling rate. Particles instead undergo intermittent acceleration episodes in regions of weak magnetic field, where their synchrotron losses are reduced, and can reach well beyond $\gamma\sim\sigma_e$, toward the synchrotron burnoff limit. This has been shown in both pair plasma \citep{Lemoine2025} and electron--proton plasma with $\sigma_i\sim1$ \citep{Gorbunov_in_prep}.

\begin{figure}
    \centering
    \includegraphics[width=\columnwidth]{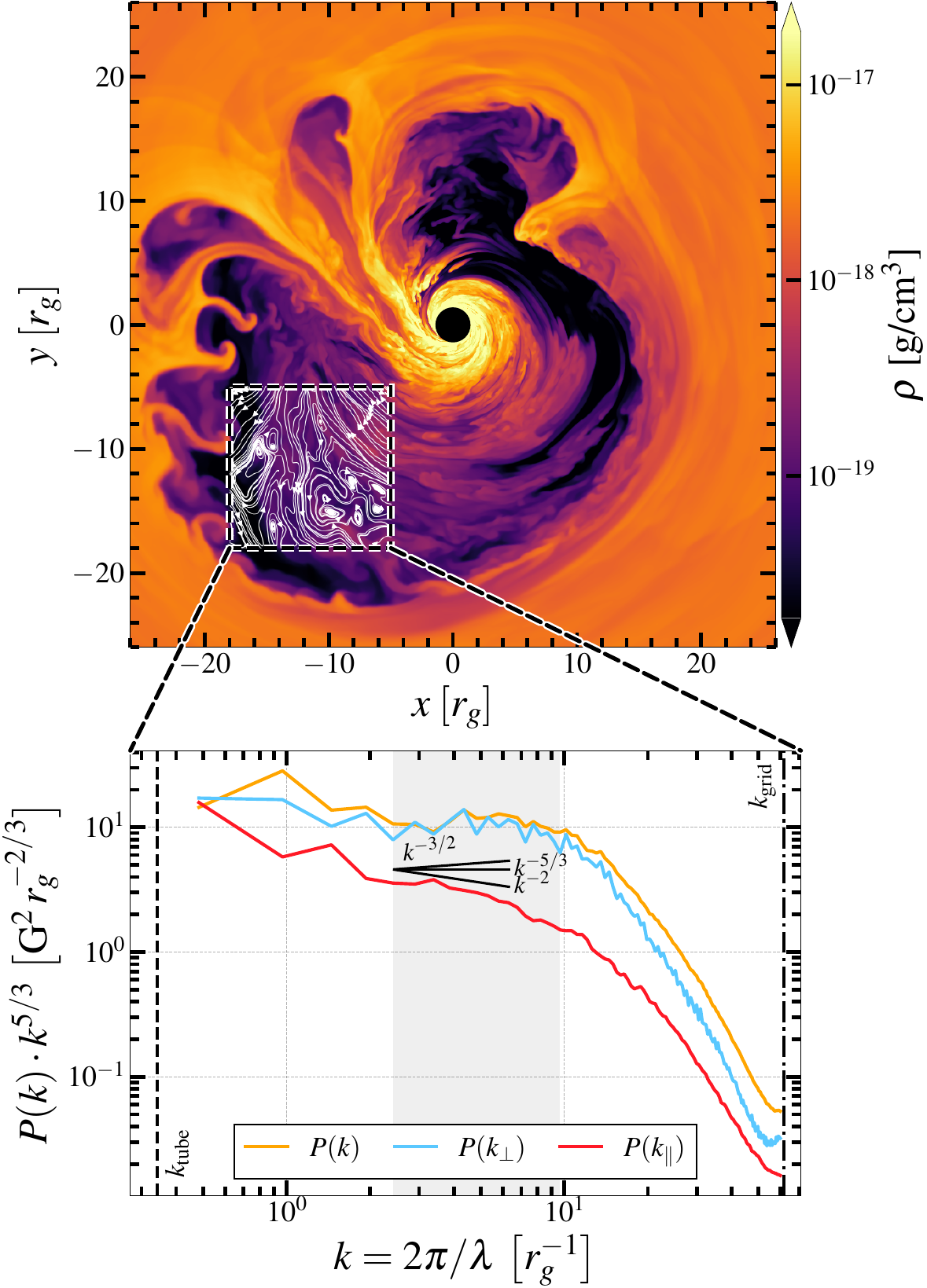}
    \caption{Magnetized turbulence inside a large flux tube. \textbf{Top:} equatorial density slice of a large, low-density tube. The dashed box ($13\,r_g$ per side) marks the region used for the power spectra, with in-plane field lines in white, which trace the fluctuating field since the mean field is vertical. \textbf{Bottom:} magnetic power spectra $P(k)$ (orange), $P(k_\perp)$ (blue) and $P(k_\parallel)$ (red) of the fluctuating field in the box, compensated by $k^{5/3}$. Black lines show reference slopes $k^{-3/2}$, $k^{-5/3}$ and $k^{-2}$. The grey band marks the approximate inertial range, above which the spectra steepen due to numerical dissipation. The dashed line marks the tube scale $k_{\rm tube}=2\pi/D_{\rm tube}$, with $D_{\rm tube}\approx\sqrt2L\approx18\,r_g$ the box diagonal, and the dash-dotted line marks the Nyquist wavenumber of the uniform grid on which the spectra are computed, $k_{\rm grid}=\pi N/L\approx62\,r_g^{-1}$. Wavenumbers are defined as $k=2\pi/\lambda$, where $\lambda$ is the wavelength.}
    \label{fig:turb_spectrum}
\end{figure}

We first quantify the turbulence in the tubes by computing a magnetic power spectrum. To maximize the inertial range, we analyze the largest tube across our simulations (Figure~\ref{fig:turb_spectrum}, top), since the smaller tubes within the flare zone have too few cells for a meaningful spectrum. We project the magnetic field onto the comoving orthonormal tetrad (see Appendix~\ref{app:tetrads}), providing locally orthonormal field components, and interpolate it onto a uniform cube of side $L=13\,r_g$ (with $N=256$ grid elements per side), the largest cube centred on the midplane that fits within the tube. We then subtract the box-averaged field, which is vertical to within $5^\circ$, and compute the power spectrum of the remaining fluctuations. The one-dimensional, isotropic spectrum $P(k)$ sums the power in spherical shells of wavenumber $k$, while the $P(k_\perp)$ and $P(k_\parallel)$ spectra sum over perpendicular and parallel mode shells with respect to the mean field. Appendix~\ref{app:spectra} gives the full procedure, including the windowing and normalization.

Figure~\ref{fig:turb_spectrum} (bottom) shows these spectra compensated by $k^{5/3}$. Most of the energy resides at the largest scales, $k\lesssim2\,r_g^{-1}$, while at $k\gtrsim10\,r_g^{-1}$ all three spectra steepen as numerical dissipation sets in, corresponding to wavelengths of about eight native cells. Between these two limits, over the grey band at $k\approx2.4$--$10\,r_g^{-1}$, the isotropic and perpendicular spectra remain nearly level, and we take this band as the inertial range of the cascade. Over this region the spectrum approaches the $k^{-5/3}$ scaling of critically balanced MHD turbulence \citep{Goldreich1995}, although the resolved range is too short to distinguish it from the $k^{-3/2}$ spectrum of dynamically aligned turbulence \citep{Boldyrev2006,Beattie2026_PRL_alignment}. The cascade is also anisotropic, with most of its power at wavenumbers perpendicular to the mean field and a smaller amplitude, steeper parallel spectrum close to the $k_\parallel^{-2}$ scaling expected from standard critical balance \citep{Schekochihin2022_MHD_turb}. Since this tube lies beyond the flare zone and has mixed with the surrounding disk for longer than the younger tubes within it (Section~\ref{sec:Evolution-of-plasma-properties}), we take its spectrum as evidence that the tubes can host an internal MHD cascade, rather than as a measure of the turbulence in the tubes that power the flares.

\begin{figure}
    \centering
    \includegraphics[width=\columnwidth]{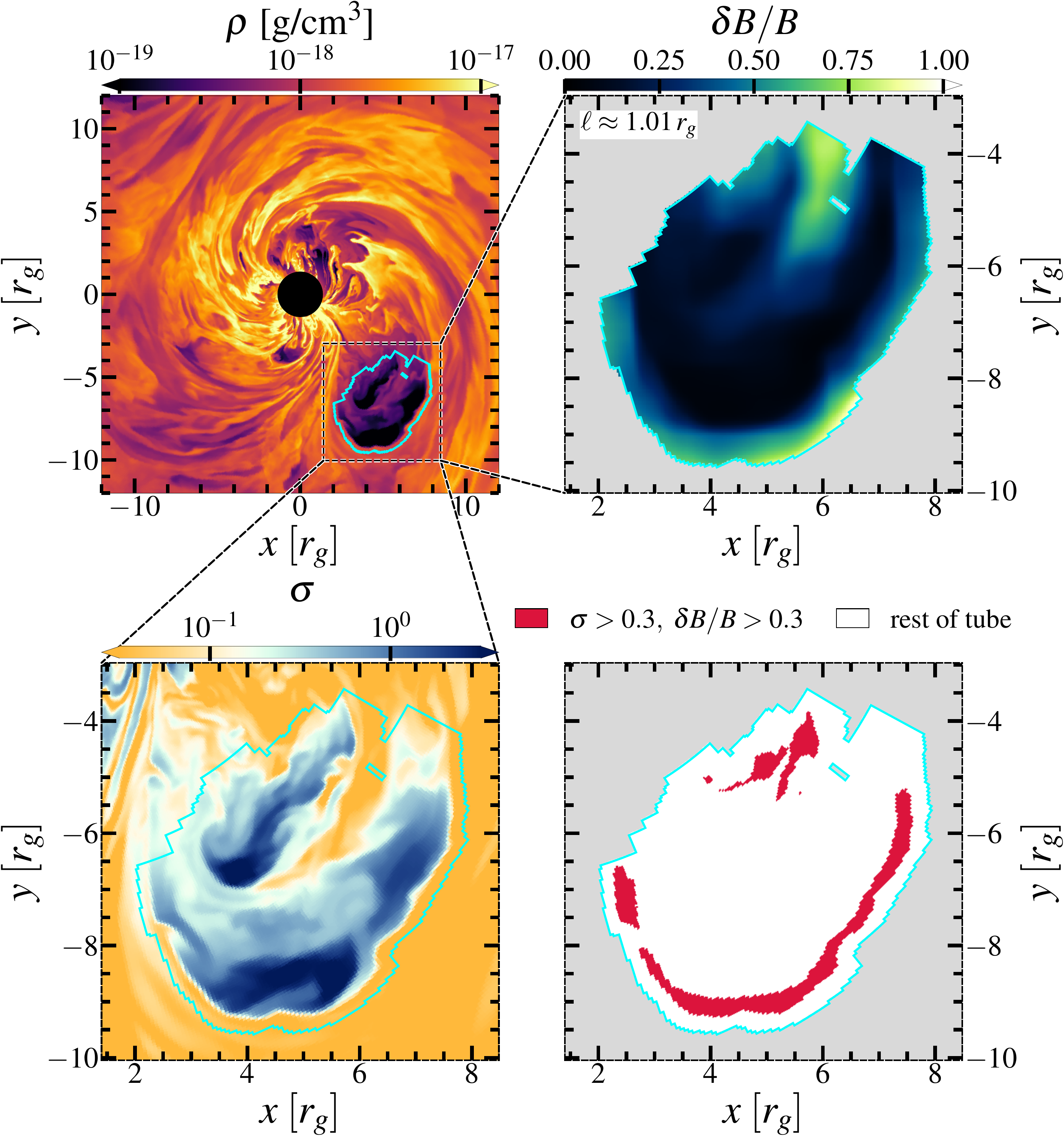}
    \caption{Magnetic field fluctuations and magnetization measured in a flux tube. \textbf{Top left:} equatorial density slice, with the tube outlined in cyan and the dashed box marking the region shown in the other panels. \textbf{Top right:} $\delta B/\bar{B}$ (Equation~\ref{eq:dBB}) on the scale $\ell\approx1\,r_g$, with regions outside the tube in grey. \textbf{Bottom left:} magnetization in the same region. \textbf{Bottom right:} tube cells with both $\sigma>0.3$ and $\delta B/\bar{B}>0.3$ (red).}
    \label{fig:turb_maps}
\end{figure}

To measure the amplitude of the fluctuations where flares are produced, we turn to a smaller tube centred within the flare zone (Figure~\ref{fig:turb_maps}, top left). Since tubes of this size are too small for a meaningful spectrum, we instead measure the local fluctuations of the magnetic field. As in the spectral analysis, we project the comoving magnetic field onto the orthonormal tetrad of Appendix~\ref{app:tetrads} and resample it onto a uniform grid. We choose a spacing of $0.023\,r_g$, the median size of the native cells, and restrict the interpolation to cells inside the tube so that no disk plasma enters the resampled field. We then slide a cube of side $\ell$ across this grid, centring it on each grid point inside the tube in turn. Within each cube we average the field vector over the points that lie inside the tube, $\langle\mathbf b\rangle_\ell$, and compute the local mean field and root-mean-squared fluctuations as
\begin{equation}
    \bar B=\big|\langle\mathbf b\rangle_\ell\big|,
    \qquad
    \delta B=\Big\langle\big|\mathbf b-\langle\mathbf b\rangle_\ell\big|^2\Big\rangle_\ell^{1/2}.
    \label{eq:dBB}
\end{equation}
 We assign their ratio $\delta B/\bar B$ to the point at the centre of the cube. Repeating this for every point inside the tube gives a map of $\delta B/\bar B$ on the scale $\ell$, in which $\bar B$ plays the role of the local guide field and $\delta B$ measures the fluctuations on scales up to $\ell$.

This measurement depends on $\ell$, since cubes smaller than the dissipation scale see only a smooth field, giving $\delta B\rightarrow0$, while cubes comparable to the tube size pick up large-scale gradients. Near the tube boundary, $\delta B/\bar B$ grows with $\ell$ before levelling off by $\ell\approx0.8$--$1\,r_g$, so we adopt $\ell\approx1\,r_g$, which captures the full boundary fluctuation while remaining well below the $\approx6\,r_g$ width of the tube.

Figure~\ref{fig:turb_maps} (top right) shows the resulting map of $\delta B/\bar B$ in the midplane. The tube interior displays only weak turbulence, with $\delta B/\bar B\approx0.1$, as expected for plasma threaded by the strong, coherent vertical field that supports the tube (Section~\ref{sec:force-balance}). The larger fluctuations are instead concentrated along the outer boundary which appears as the bright rim in the top right panel. Here we find a median $\delta B/\bar B\approx0.4$, with individual values approaching unity. Comparable fluctuations are also found along an inflowing stream that enters the tube from the direction of the black hole, likely associated with the outflow from the equatorial current sheet (Section~\ref{sec:injection}).

Efficient particle acceleration is favoured in highly magnetized turbulence \citep{Comisso2018,Comisso2019,gorbunov_2025}. The acceleration sites within the flux tube must therefore coincide with regions of both large magnetic field fluctuation amplitude and high magnetization $\sigma$.
We find the magnetization reaches maximum just inside the outer boundary (Figure~\ref{fig:turb_maps}, bottom left), with $\sigma>1$ in a crescent consistent with the sawtooth profile of Section~\ref{sec:tube-quantities}, and falls to $\sigma\approx0.08$ in the outermost cells, where the tube plasma has mixed with the disk. 
Highly magnetized regions with high-amplitude turbulence are located near the flux tube boundaries. The red cells in the bottom-right panel mark where these two conditions favourable for particle acceleration overlap, that is, cells with both\footnote{These thresholds are used only to locate the overlap and carry no particular physical significance.} $\sigma > 0.3$ and $\delta B/\bar{B} > 0.3$. 

\citet{Gorbunov_in_prep} simulate synchrotron-cooled electron--proton turbulence with $\sigma_i\approx1$ and $\delta B/B_0\sim1$. At the mean acceleration rate, electrons in such turbulence would cool well before reaching X-ray-emitting energies. They find instead that frequent intermittent acceleration episodes, with rates approaching the Bohm limit, carry a substantial fraction of electrons to the synchrotron burnoff limit, also observed by \cite{Lemoine2025}. In the fields we measure in our tubes, this limit lies at $\gamma\sim10^7$, well above the $\gamma\approx10^5$ needed for X-rays, making turbulence a viable acceleration channel for X-ray emission.

From their simulated electron energy distributions, \citet{Gorbunov_in_prep} construct a synchrotron model in which the X-ray-to-NIR luminosity ratio scales as $\sigma^{1.9}B^{-0.85}L^{-0.9}$ for a turbulent region of size $L$. Reproducing the X-ray-to-NIR luminosity ratio of $\approx0.5$ observed by \citet{GRAVITY2021} then requires
\begin{equation}
    \sigma\gtrsim\sigma_{\rm X}\approx0.9\left(\frac{B}{30\,{\rm G}}\right)^{0.45}\left(\frac{L}{1\,r_g}\right)^{0.47},
    \label{eq:sigmaX}
\end{equation}
where we normalize to a $\approx30$\,G field typical of tubes within the flare zone (Figure~\ref{fig:plasma_properties_vs_radius}) and to $L\approx\ell\approx1\,r_g$, the scale on which the boundary fluctuations saturate. The driven turbulence in \citet{Gorbunov_in_prep} reaches $\delta B\gtrsim B_0$. The values studied there are higher than the median turbulent fluctuation amplitude observed in our simulations, $\delta B/\bar{B} \approx 0.4$, and therefore motivates further study of turbulence in these intermediate regimes. Nevertheless, our simulations still contain regions with $\delta B/\bar{B} \gtrsim 1$, which are therefore viable candidates for turbulence-driven X-ray emission. Moreover, the turbulent fluctuations at the boundaries are likely driven by the RTI, whose fastest-growing modes lie at scales not resolved by our GRMHD simulations (Section~\ref{sec:RTI}). Our median value should therefore be regarded as a lower bound on the amplitude of the turbulent fluctuations. 

If turbulence does accelerate electrons at these amplitudes, magnetization would regulate the turbulent channel in the same way as it regulates the RTI channel. RTI-induced reconnection produces a NIR spectrum as hard as that observed only if the NIR-emitting electrons lie below the break of the accelerated distribution at $\gamma\sim\sigma_e$ (Section~\ref{sec:RTI}). At 30\,G these electrons have $\gamma\approx9\times10^{2}$, which requires $\sigma_i\gtrsim0.5$, about half of $\sigma_{\rm X}\approx0.9$. Since the magnetization of the tubes declines with radius (Figure~\ref{fig:plasma_properties_vs_radius}), the boundary plasma reaches $\sigma_{\rm X}$ at a smaller radius than the value needed for the NIR emission. Turbulence would therefore sustain X-ray-emitting electrons over a smaller radial range than RTI-induced reconnection sustains NIR-emitting ones.

\section{Discussion}\label{sec:Discussion}
\subsection{A Self-Consistent Flare Model}
\begin{figure*}
\centering
\includegraphics[width=\textwidth]{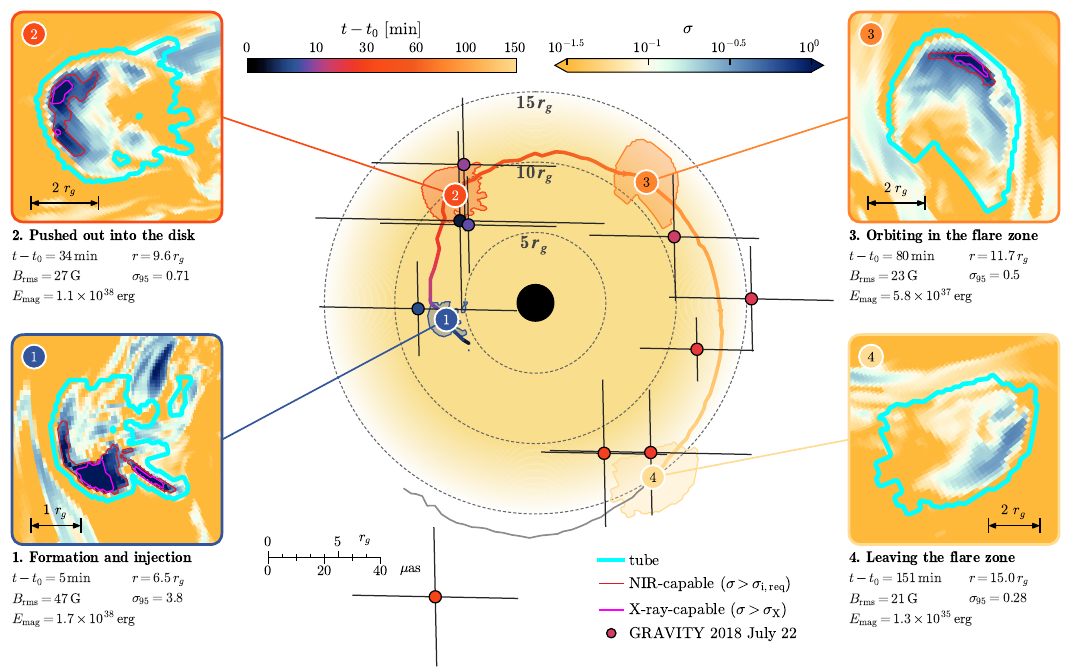}
\caption{Evolution of a tracked flux tube in the prograde torus simulation, from its formation to its departure from the flare zone. \textbf{Centre:} Trajectory of the tube's midplane centroid, coloured by the time elapsed since its initial identification, $t-t_0$. The tube's footprint is shown in the corresponding colour at each of the four numbered phases. The grey line continues the track for 90 minutes after the tube leaves the flare zone. Dashed circles mark radii of 5, 10, and $15\,r_g$, the event horizon is shown in black, and gold shading marks the GRAVITY-inferred flare zone as in Figure~\ref{fig:orbital_kinematics}. Scatter points show the GRAVITY astrometry of the 2018 July 22 flare \citep{Gravity2018}, de-projected to the orbital plane for the inclination and position angle of their best-fitting orbit, with the median flare position placed at the black hole, and coloured by the time since the first exposure. The simulation is viewed from the side on which the tube orbits clockwise and rotated in azimuth to align the two tracks. The ruler converts between $r_g$ and $\mu$as. \textbf{Insets:} equatorial slices of the magnetization $\sigma$ around the tube at each phase, with the tube outlined in cyan and NIR-capable cells ($\sigma > \sigma_{i,\rm req}$, as in Figure~\ref{fig:Recon_Fraction}) outlined in red, and X-ray-capable cells ($\sigma>\sigma_{\rm X}$, Equation~\ref{eq:sigmaX} with the local field strength and $L=1\,r_g$) outlined in magenta. Beneath each inset are the time and radius of the tube, together with quantities measured over its core: the root-mean-square field strength $B_{\rm rms}$, the 95th percentile of $\sigma$, $\sigma_{95}$, and the magnetic energy contained in the NIR-capable cells, $E_{\rm mag}$, which is smoothed with a 6-minute running median.}
\label{fig:storyboard}
\end{figure*}

In this section we combine the results of Sections~\ref{sec:anatomy}--\ref{sec:powering-emission}, from formation and confinement to transport, plasma evolution, and electron acceleration, into a unified model of how a flux tube could power a flare from Sgr~A*, from onset to shutoff. Figure~\ref{fig:storyboard} illustrates this model with a representative tube from the prograde torus simulation, followed through four stages of its evolution, from formation at $r \approx 6.5\,r_g$ to its exit from the flare zone (Section~\ref{sec:orbital-kinematics}) $\sim$2.5 hours later. The tube's magnetic field strength and magnetization broadly reflect the population trends in Figure~\ref{fig:plasma_properties_vs_radius}, and its fraction of NIR-capable cells, $f_{\rm NIR}$ (Section~\ref{sec:RTI}), declines with radius as in the retrograde tubes of Figure~\ref{fig:Recon_Fraction}, although more steeply. Its evolution is otherwise characteristic of tubes launched within this region.

In this model, a flare begins with a flux eruption, during which a halo of disk material briefly shields the resulting equatorial current sheet from the jet (\citealt{Chow2026}; Section~\ref{sec:injection}). Reconnection during this mass-loaded phase could inject the NIR-emitting electrons, which cool to the observed spectrum once they reach the tube (Section~\ref{sec:injection}). Panel~1 of Figure~\ref{fig:storyboard} shows the tube five minutes after we first identify it, while it is likely still being supplied with plasma and magnetic flux by the current sheet, consistent with its irregular footprint and the disordered force balance we found during formation (Section~\ref{sec:force-balance}). Even at this stage, about two-fifths of its core already exceeds the magnetization required for RTI-induced reconnection to accelerate NIR-emitting electrons (Section~\ref{sec:RTI}), outlined in red in the inset, and a smaller region along its most magnetized edge also meets the X-ray requirement, outlined in magenta.

Our estimates further suggest that, during injection, the two bands may be powered in different places. The X-ray-emitting electrons would cool within $\approx2$--$4$\,s (Equation~\ref{eq:synchrotron-cooling-time}), travelling at most $c\,t_{\rm cool}\approx0.1$--$0.2\,r_g$, so that the X-rays would be confined to tracing out the reconnection layer and its exhaust. The NIR-emitting electrons, by contrast, could survive for $\approx2$--$5$\,min, long enough to be carried into the tube. X-rays from this phase would appear at the onset of the flare, with a harder spectrum than that of observed flares (Section~\ref{sec:injection}), and would last only as long as the mass-loaded phase. This phase ends once the halo is consumed and cannot outlast the sheet, which persists for less than the $\approx50$\,min of a typical flare (Sections~\ref{sec:sheet-timescales} and \ref{sec:injection}). While it lasts, the equatorial current sheet would reconnect continuously and would likely remain connected to the tube.

Once the equatorial current sheet stops supplying the tube with freshly accelerated plasma, sustaining the X-ray flare requires the X-ray-emitting electrons to be re-accelerated at the tube boundary alongside the NIR-emitting ones. RTI-induced reconnection could supply them, assuming that the extent of the nonthermal tail in kinetic simulations scales with the box size and hence with the length of the reconnection layer (Section~\ref{sec:RTI}). Turbulence could also do so, given the large-amplitude fluctuations, $\delta B/\bar{B}\approx0.4$--$1$, that we measure at the tube boundary (Section~\ref{sec:turbulent-acceleration}). The X-ray flare could then accompany the NIR flare well beyond this initial current sheet phase. Every injection that produces X-ray-emitting electrons would also supply NIR-emitting ones. At the tube boundary, both mechanisms require a higher magnetization to sustain X-ray-emitting electrons than NIR-emitting ones. For turbulence, the requirement is roughly twice as high (Section~\ref{sec:turbulent-acceleration}). For RTI-induced reconnection, the electrons are accelerated into a broken power law, which is hard ($p\approx1$) below $\gamma\sim\sigma_e$ and steep ($p\approx3.5$) above it (Section~\ref{sec:RTI}). The NIR-emitting electrons, with $\gamma\sim10^3$, reproduce the observed NIR spectrum only if they lie on the hard part, which requires $\sigma_i>\sigma_{i,\rm req}\approx0.3$--$0.6$. The fraction of the tube's core that meets this requirement, $f_{\rm NIR}$, falls from most of the core near launch to less than a tenth by $15\,r_g$ (Figure~\ref{fig:Recon_Fraction}). The X-ray-emitting electrons, with $\gamma\sim10^5$, instead lie on the steep tail, a factor of $\approx50/\sigma_i$ above the break. Since the tail falls off steeply, the number of electrons accelerated to these energies drops rapidly as the magnetization decreases. The X-ray emission is therefore sustained most easily in the most magnetized plasma near launch, where $\sigma_i\gtrsim10$ places these electrons within a factor of $\approx5$ of the break. Since the magnetization of the boundary plasma declines as the tube migrates outward (Figure~\ref{fig:plasma_properties_vs_radius}), the X-ray emission would shut off first, while the tube continues to sustain NIR emission. The tube of Figure~\ref{fig:storyboard} illustrates this higher magnetization threshold for the X-ray emission. In panels~1 to~3 its X-ray-capable cells ($\sigma>\sigma_{\rm X}$, Equation~\ref{eq:sigmaX}) occupy only the most magnetized part of its NIR-capable region ($\sigma>\sigma_{i,\rm req}$), and both are gone by the time it leaves the flare zone at $\approx150$\,min. X-ray flares should therefore always have NIR counterparts \citep{Neilsen2013, Boyce2019}, but not the reverse. The X-ray flare should also fade before the NIR flare, ending once the boundary magnetization falls below the X-ray requirement. This matches the few flares observed simultaneously in both bands, in which the X-ray and NIR emission peak together to within minutes but the NIR flare lasts longer \citep{DoddsEden2009,Ponti2017,Boyce2019}.

Panels~2 and~3 show the tube while its emission would be sustained at the boundary, as it is pushed outward and begins to orbit within the flare zone. In panels~1 to~3, the conditions favourable for powering NIR emission occur along its outer edge (red outlines), consistent with the sawtooth structure identified in Section~\ref{sec:tube-quantities}. This localization suggests that the most strongly magnetized plasma, rather than the tube's mean magnetization, is likely to dominate the emission. The strongest field fluctuations occur in the tube's outermost layer (Figure~\ref{fig:turb_maps}), so both acceleration mechanisms operate in the same region and may work in tandem. Neither, however, can be fully assessed at our employed numerical resolution. The narrowest RTI fingers are unresolved (Section~\ref{sec:RTI}), and the RTI modes that likely drive the boundary fluctuations grow fastest at scales we do not resolve (Section~\ref{sec:turbulent-acceleration}). We may therefore underestimate the fluctuation amplitudes that would arise at higher resolution. Our density floor also caps the magnetization of the plasma supplied to the tube (Section~\ref{sec:RTI}), so the magnetization of its boundary may be underestimated as well. The extent of the nonthermal tail in kinetic simulations of reconnection is likewise likely set by the box size (Section~\ref{sec:RTI}).

Regardless of these limitations, we find that the conditions for powering a flare fade as the tube radially migrates. Expansion in response to the declining disk pressure (Section~\ref{sec:tube_size}) and mixing with disk material (Section~\ref{sec:Evolution-of-plasma-properties}) both lower the magnetization of the tube, so that beyond $\approx12\,r_g$ its capacity to power a flare declines rapidly (panel~4), even though the tube structure itself survives well beyond this point. How quickly a tube expands and mixes therefore determines how long it can sustain the emission, and since both proceed as the tube migrates outward, this timescale is ultimately set by its radial velocity. Each tube is launched by the reconnection outflow at speeds approaching the Alfv\'en velocity of the reconnecting plasma \citep{Ripperda2022}, so tubes differ mainly in how their velocity is split between its radial and azimuthal components. We find that this split depends primarily on the black hole spin and the angular momentum of the accretion flow, with tubes in low-angular-momentum flows migrating outward fastest and retrograde tubes remaining in the flare zone the longest (Section~\ref{sec:orbital-kinematics} and Figure~\ref{fig:orbital_kinematics}). The tube of Figure~\ref{fig:storyboard} remains in the flare zone for $\approx2.5$ hours, with its NIR-capable region shrinking steadily and vanishing shortly before it leaves, suggesting that it could sustain NIR emission for up to $\approx2$ hours, whereas tubes with larger radial velocities would accelerate particles over correspondingly shorter times. Matching the timescales of the flares tracked by GRAVITY therefore suggests that tubes need to be ejected such that they complete roughly one orbit in about an hour \citep{Gravity2023}, with enough radial velocity to leave the flare zone in that time span. For a tube launched inside $\sim10\,r_g$, this corresponds to near-Keplerian azimuthal motion combined with a radial drift of only $\sim0.03$--$0.05\,c$. The tube of Figure~\ref{fig:storyboard}, which drifts outward at $\approx0.02\,c$ but orbits at only $\approx0.3$--$0.4$ of the local Keplerian rate, comes within a factor of two of the radial requirement but falls well short of the azimuthal one. We discuss this tension, and the effects that may ease it, in Section~\ref{sec:disc-kinematics}.

The same tracked tube of Figure~\ref{fig:storyboard} also allows us to gauge the energy involved in a flare. We find that the magnetic energy contained in its NIR-capable cells is $E_{\rm mag}\approx1$--$2\times10^{38}$\,erg for the first $\approx70$\,min, after which it falls by more than an order of magnitude before the tube reaches the edge of the flare zone. A typical NIR flare of $10^{34}$\,erg\,s$^{-1}$ lasting an hour radiates $\approx20$--$40$\% of this energy, while the brightest flares radiate several times more. We stress, however, that $E_{\rm mag}$ should be read as an order-of-magnitude gauge rather than as a fixed energy reservoir. The field that reconnects inside the fingers is the toroidal field of the disk, whereas the vertical field of the tube that dominates $E_{\rm mag}$ acts as the guide field and is not released (Section~\ref{sec:RTI}). The two are comparable by construction, since the pressure balance at the tube boundary sets the energy density of the reconnecting field to that of the tube field divided by $1+\beta_{\rm disk}\approx6$ (Equation~\ref{eq:guide_ratio}), which is why $E_{\rm mag}$ gives the right order of magnitude. The reconnecting field is also continuously dragged into the tube by the fingers, so that energy is supplied from the disk for as long as the RTI remains active, and the energy within the tube at any one time does not limit what it can radiate. With this caveat, the comparison suggests that a single tube could power a typical NIR flare, in line with \citet{Porth2021}, whereas the brightest flares would require larger tubes or a faster supply of disk field.

\subsection{Orbital Kinematics and the Tension with Observed Periods}\label{sec:disc-kinematics}
The orbital motion of the tubes remains the main point of tension between our simulations and the observations. Circularized tubes in our torus simulations orbit with periods of $\approx2$--$9$ hours, and those in our wind-fed simulations with periods of no less than $\approx6$ hours (Section~\ref{sec:orbital-kinematics}), in contrast to the $\approx60$\,min orbital period inferred by GRAVITY \citep{Gravity2023} and to typical flare durations of $\approx50$\,min in the NIR \citep{vonFellenberg2023} and X-rays \citep{Sumners2026}. The tube of Figure~\ref{fig:storyboard}, for example, completes only two-thirds of an orbit in the $\approx2.5$ hours it spends in the flare zone, where a Keplerian orbit would complete roughly two. The GRAVITY astrometry of the 2018 July 22 flare, overlaid in Figure~\ref{fig:storyboard}, follows an arc of similar size and sense to the track of the tube, but covers in $\approx30$\,min what takes the tube nearly two hours. Fast-orbiting tubes may still form, since \citet{Porth2021} report at least one with a substantially shorter orbital period, but they appear to be rare. What our results establish is that this tension is universal across a wide range of simulated initial conditions and grows more severe for lower-angular-momentum flows.
 
Two considerations may soften this tension. First, we find that some tubes attain or exceed the Keplerian rate at $10\,r_g$, and hence the orbital rate inferred by GRAVITY, during the first 10--15\,min after ejection (bottom row of Figure~\ref{fig:orbital_kinematics}). This is when they are launched at their peak velocity and, coinciding with injection, may be at their brightest, raising the possibility that the observed hot spots correspond to tubes caught in this stage. This phase is, however, shorter than the $\sim1$\,hour over which the astrometric loops are followed, so it could account for the observed kinematics only if extended by the effects discussed below. Second, the observational case for rapid, multi-orbit motion is less clear than is often assumed. Of the four flares with GRAVITY astrometry, only that of 2018 July 28 shows more than one full rotation, with its polarization tracing $\approx1.3$ loops at a period of $\approx48$\,min \citep{Gravity2018}, and even this does not rule out two tubes launched in succession. The polarimetric loops of the other NIR flares cover at most one period \citep{Gravity2023}, although the number of loops per orbit also depends on the magnetic field geometry and viewing angle \citep{Gelles2021}. The same holds for the polarimetric signatures at millimetre wavelengths \citep{Wielgus2022, Michail2026}. Orbital motion is also often inferred from quasi-periodic substructure and double peaks in NIR and X-ray light curves \citep[e.g.][]{Genzel2003, Haggard2019}, yet long-term NIR monitoring finds no significant periodicity on near-horizon orbital timescales \citep{Do2009, Witzel2018}, which \citet{vonFellenberg2024} show is compatible with orbital motion only for particular viewing geometries and intrinsic timescales. The astrometric loops and double-peaked light curves of bright flares are commonly modelled as an orbiting hot spot undergoing particle injection \citep{vonFellenberg2023, vonFellenberg2025}, but double peaks need not imply multiple orbits. Injection during the de-boosted part of an orbit can power one peak and boosting as the injection fades the other, and \citet{vonFellenberg2025} model the double peak of their flare with two injection episodes rather than two orbits. Since our results point to the tube boundary as a natural source of such injection (Section~\ref{sec:RTI}), a slowly orbiting tube might reproduce these signatures as readily as a Keplerian hot spot. The orbiting hot-spot fit to the astrometry is also open to interpretation, since \citet{Matsumoto2020} find that the loop of the 2018 July 22 flare (Figure~\ref{fig:storyboard}) was traversed too quickly for any orbiting fluid element, Keplerian or otherwise, and favour a pattern moving through the flow instead.
 
Two physical effects could also result in faster-orbiting flux tubes. \citet{Ripperda2020} showed that the current sheets in ideal GRMHD reconnect at $\sim0.01\,c$ rather than the $\sim0.1\,c$ in collisionless plasma, and \citet{savelli2026} find that such a faster reconnection rate produces a significantly larger fraction of the outflow moving at Alfv\'enic speeds, $\sim c$. Since a tube inherits its initial velocity from this outflow, a faster rate could launch tubes into the flow more rapidly and possibly prolong their fast phase. Tubes may accordingly be ejected more slowly in our simulations than in general-relativistic kinetic simulations \citep{Galishnikova2023,Mehlhaff2026}. The tubes may also spin up the inner flow over timescales longer than our simulations, which never reach a long-term steady state. \citet{Galishnikova2025}, for example, find that flux eruptions can substantially restructure the inner flow. For this to occur, however, the tubes would likely need to draw their angular momentum from the black hole rather than from the disk, through the residual magnetic connection to the jet found by \citet{Nalewajko2026}, since we find that their specific angular momentum grows as they migrate outward (Section~\ref{sec:orbital-kinematics}).
 
The comparison is further complicated by where the emission originates. The NIR-capable cells of Figure~\ref{fig:storyboard} lie on the side of the tube facing away from the black hole, so the photocentre of a flaring tube may be displaced outward from the centroids tracked in Figure~\ref{fig:orbital_kinematics} by a fraction of a tube width, which is already several $r_g$ at launch and comparable to the uncertainties on the astrometric flare radii. A direct comparison with GRAVITY is therefore likely to require ray tracing the emission rather than tracking the tube. Finally, the kinematics may constrain the inflow itself. Among our simulations, the retrograde torus comes closest to the observations, with tubes that form inside the flare zone and orbit fastest, while the Bondi tubes show no coherent rotation at all. This suggests that the orbital motion observed during flares requires an inner accretion flow with substantial angular momentum. The wind-fed simulations, which are the most directly informed by the observed gas supply, produce periods of $\sim6$\,hours or longer but are also our lowest-resolution runs, so higher-resolution wind-fed simulations are needed to establish whether the angular momentum actually supplied to Sgr~A* is compatible with the observed kinematics. We note that all of the accretion flows considered here are aligned or counter-aligned with the black hole spin. Since the orbital motion of the tubes depends on both the angular momentum of the inflow and the geometry of their ejection relative to the disk (Section~\ref{sec:orbital-kinematics}), a disk that is warped or misaligned with the spin axis may further alter their orbits, which we leave to future work.
 
 \subsection{Other Observational Constraints}\label{sec:disc-observations}
Beyond their kinematics, the tubes appear consistent with several other constraints on the flaring region. The tubes are launched with footprints of $\sim10\,r_g^2$ (Figure~\ref{fig:size_vs_radius}), or $\approx3.5\,r_g$ across, comparable to the $R\lesssim3$--$6\,r_g$ implied by the minute-scale NIR variability (Section~\ref{sec:Intro}). Although the tubes grow to $\approx11\,r_g$ across by $15\,r_g$, we find their strongest fluctuations confined to a boundary layer no more than $\approx1\,r_g$ thick (Section~\ref{sec:turbulent-acceleration}), so rapid variability could persist even in large tubes. Our force balance analysis shows that the tube interiors are supported by vertical field (Section~\ref{sec:force-balance}), in agreement with the predominantly poloidal field inferred from the NIR and millimetre $Q$--$U$ loops \citep{GRAVITY2020c, Wielgus2022, Gravity2023}. The $\sim20$--$100$\,G fields of the tubes are also comparable to the $B\approx40$--$70$\,G inferred from the synchrotron cooling of the JWST flares \citep{vonFellenberg2025, Yusef-Zadeh2025}, which supports the accretion rate used to scale our simulations (Section~\ref{sec:numerical-setup}).

We note, however, that the very nature of invoking this model to explain flares necessitates the formation of a jet, a feature that has not been observationally confirmed in the Galactic Centre \citep{Issaoun2019, EHT2022I}. This apparent tension does not rule out the arrested state. Wind-fed GRMHD simulations that source the accretion flow directly from the observed Wolf--Rayet stellar winds evolve into a MAD configuration on horizon scales \citep{Ressler2020}, demonstrating that the arrested state is a plausible outcome for Sgr~A* rather than an artifact of idealized initial conditions. The absence of a clearly detected jet can instead be attributed to a combination of its disruption near the black hole and the difficulty of observing it. In idealized simulations of zero-angular-momentum accretion onto a rapidly spinning black hole, the jet is disrupted or strongly suppressed before it can propagate to large scales \citep{Ressler2021,Lalakos2024,Galishnikova2025}. \citet{Galishnikova2025} attribute this to turbulence driven by flux eruptions, which restricts the subsequent inflow of magnetic flux and strongly suppresses the jet once the Bondi radius is sufficiently large, while the field on horizon scales remains dynamically strong.

Even where a jet does persist, \citet{Chavez2024} show that its emission would fall below the detection threshold of current very-long-baseline interferometric arrays, due to interstellar scattering, source variability, and the intrinsic faintness of the outflow. They conclude that existing non-detections of a jet in Sgr~A* are consistent with MAD simulations that produce one. The absence of a clear jet is therefore compatible with the MAD scenario underlying our model.

\subsection{Observational Tests}\label{sec:predictions}
In astrometry, the model predicts motion that differs from that of a hot spot on a fixed circular orbit. The NIR photocentre should lie closest to the black hole at the onset of a flare, during injection, and then drift outward by several $r_g$, as the tube of Figure~\ref{fig:storyboard} does in migrating from 6.5 to $15\,r_g$. Its angular velocity should be highest in the first 10--15\,min and decline afterward (Section~\ref{sec:orbital-kinematics}). The existing GRAVITY tracks close a loop in about an hour (Figure~\ref{fig:storyboard}), in tension with the slow circularized motion of our tubes (Section~\ref{sec:disc-kinematics}), so astrometry of longer flares would show whether the motion slows and spirals outward as predicted. A statistical sample of flare tracks could also constrain the angular momentum of the inner flow, since tubes in lower-angular-momentum flows drift outward faster and orbit more slowly (Figure~\ref{fig:orbital_kinematics}).

At higher energies, the flare spectrum may extend well beyond the X-ray band. The reconnection layers in the tubes are $\sim1\,r_g$ long, far larger than those of existing kinetic simulations, so electrons may continue to be accelerated beyond the Lorentz factors those simulations reach (Section~\ref{sec:RTI}), up to the radiation-reaction limit $\gamma_{\rm rad}$ (Equation~\ref{eq:gamma_rad}), with an exponential cutoff above it \citep{Sanchez-Maes_in_prep}. The synchrotron spectrum would then extend to the burnoff energy, $\varepsilon_c\approx16\,(\eta_{\rm rec}/0.1)$\,MeV (Section~\ref{sec:bare-sheet}), which is $\approx16$\,MeV in the equatorial current sheet and $\approx5$\,MeV for the $\eta_{\rm rec}\approx0.03$ that \citet{Sanchez-Maes_in_prep} find for $B_g\approx B_0$. Such emission is unlikely to be detectable, however, since even the bare current sheet, which radiates most of its power at these energies, delivers only $\approx7\times10^{-3}$\,photons\,cm$^{-2}$ above $\varepsilon_c$ per eruption (Equation~\ref{eq:bare_spectrum}), so that proposed MeV telescopes with effective areas of $\sim10^3$\,cm$^2$ would collect fewer than ten photons against several hundred background counts from the Galactic Centre \citep[e.g.][]{DeAngelis2017}. The tubes would be fainter still, since the observed flares are flat or declining in $\nu F_\nu$ through the X-ray band \citep{Ponti2017,Haggard2019}, so how far the acceleration proceeds is constrained only by the hard X-ray spectrum of the flares, where a break is so far excluded below 20\,keV \citep{Zhang2017}.

\section{Conclusion}\label{sec:Conclusion}
We have identified and tracked magnetic flux tubes ejected during flux eruptions in GRMHD simulations representing Sgr~A*, spanning a range of black hole spins and accretion flows, from rotationally supported tori to zero-angular-momentum and wind-fed inflows, and assessed their ability to power its observed flares. We find that tubes ejected into accretion flows with angular momentum circularize and orbit with periods of several hours. Retrograde tubes form closest to the black hole and orbit the fastest, while tubes in lower-angular-momentum flows orbit slower and migrate outward the fastest. The tubes are supported by their own vertical magnetic field and confined by the thermal and magnetic pressure of the surrounding disk. As they migrate outward, they therefore expand, weakening their field and their magnetization while retaining their most magnetized plasma at their outer boundary. Our estimates suggest that reconnection of mass-loaded plasma in the equatorial current sheet could inject the nonthermal electrons responsible for the NIR emission at the onset of a flare, but only for a fraction of the lifetime of the sheet, which is itself shorter than a typical flare. RTI-induced reconnection and turbulence at the tube boundary could then sustain the NIR-emitting electrons across the flare zone, until the declining magnetization shuts these acceleration channels off. In this model, a single tube could power a NIR flare for up to $\approx2$\,hours. Powering the X-ray emission requires the same reconnection and turbulence at the tube boundary, with turbulence strong enough and reconnection layers large enough to accelerate electrons to X-ray-emitting energies. Since the X-ray emission requires higher magnetization than the NIR emission, it would end first, consistent with X-ray flares always being accompanied by NIR counterparts. The main open questions are whether either channel can sustain the X-ray emission for as long as the observed X-ray flares, and why the tubes take several hours to complete an orbit, far longer than the $\approx60$\,min period inferred by GRAVITY and the typical duration of a flare.

Several extensions of this work will address these questions directly. First, we will run the Bondi simulations with the angular momentum of the wind-fed simulations of \citet{Ressler2023}, combining the physically motivated inflow of those models with higher resolution. These simulations will include adaptive mesh refinement that follows the tubes, to resolve the boundary layer where the RTI fingers and field fluctuations relevant to particle acceleration develop. They will also adopt the non-uniform resistivity prescription of \citet{Ripperda2026} to recover the reconnection rate expected in collisionless plasma, allowing us to test how a faster reconnection rate changes the orbital kinematics of the tubes. Second, we will run simulations with a higher magnetization ceiling, or with a force-free treatment of the jet \citep{Komissarov2024}, to ensure that the density floors do not limit the magnetization of the tubes. Finally, we will ray trace the tubes with polarized radiative transfer, constructing cell-by-cell electron distribution functions from the local magnetization, field fluctuations, and guide-field ratio together with the results of kinetic simulations of the two proposed scenarios \citep{Sanchez-Maes_in_prep,Gorbunov_in_prep}. This will allow us to compute light curves, astrometric tracks, and polarization signatures directly from the simulations, and to compare them with GRAVITY, JWST, and Chandra observations of individual flares.

\begin{acknowledgments}
We thank Alicia Savelli and Norman Murray for insightful conversations throughout this project, and Matthew Nesom for proofreading the manuscript. This research was supported in part by grant NSF PHY-2309135 to the Kavli Institute for Theoretical Physics (KITP). This research was supported by the International Space Science Institute (ISSI) in Bern, through ISSI International Team project \#24-610, and we thank the ISSI team for their generous hospitality.
B.R. acknowledges the support of the Natural Sciences and Engineering Research Council of Canada (NSERC) funding reference numbers RGPIN-2023-04844 and ALLRP 592744. B.R. and AP are supported by a grant from the Simons Foundation (MP-SCMPS-00001470). B.R. is supported by the Canadian Space Agency (23JWGO2A01). GM is supported by a Canadian Institute of Theoretical Astrophysics (CITA) postdoctoral fellowship and acknowledges support from the Simons Collaboration on Extreme Electrodynamics of Compact Sources (SCEECS) and Simons Foundation grant 00001470. The computational resources and services used in this work were partially provided by facilities supported by the VSC (Flemish Supercomputer Center), funded by the Research Foundation Flanders (FWO) and the Flemish Government -- department EWI, and by SciNet, Compute Ontario and the Digital Research Alliance of Canada (alliancecan.ca), compute allocation rrg-ripperda. J.~R.~B. is supported by NASA through NASA Hubble Fellowship grant HST-HF2-51597.001-A, awarded by the Space Telescope Science Institute and administered by AURA for NASA under contract NAS5-26555. This research was facilitated by Multimessenger Plasma Physics Center (MPPC, AP), NSF grant No. PHY-2629481. EG was partially supported by NSF Cyberinfrastructure for Sustained Scientific Innovation grant 2311800. SSM and AP were partially supported by NASA through ATP award 80NSSC24K1238, and by grant JWST-GO-07532.022-A, issued by the Space Telescope Science Institute, which is operated by the Association of Universities for Research in Astronomy, Inc., under NASA contract NAS 5-03127. AP additionally acknowledges support by an Alfred P. Sloan Fellowship, and a Packard Foundation Fellowship in Science and Engineering.
\end{acknowledgments}

%



\appendix

\section{Flux Tube Identification Algorithm}\label{app:tube-finder}
\begin{figure}
    \centering
    \includegraphics[width=0.99\linewidth]{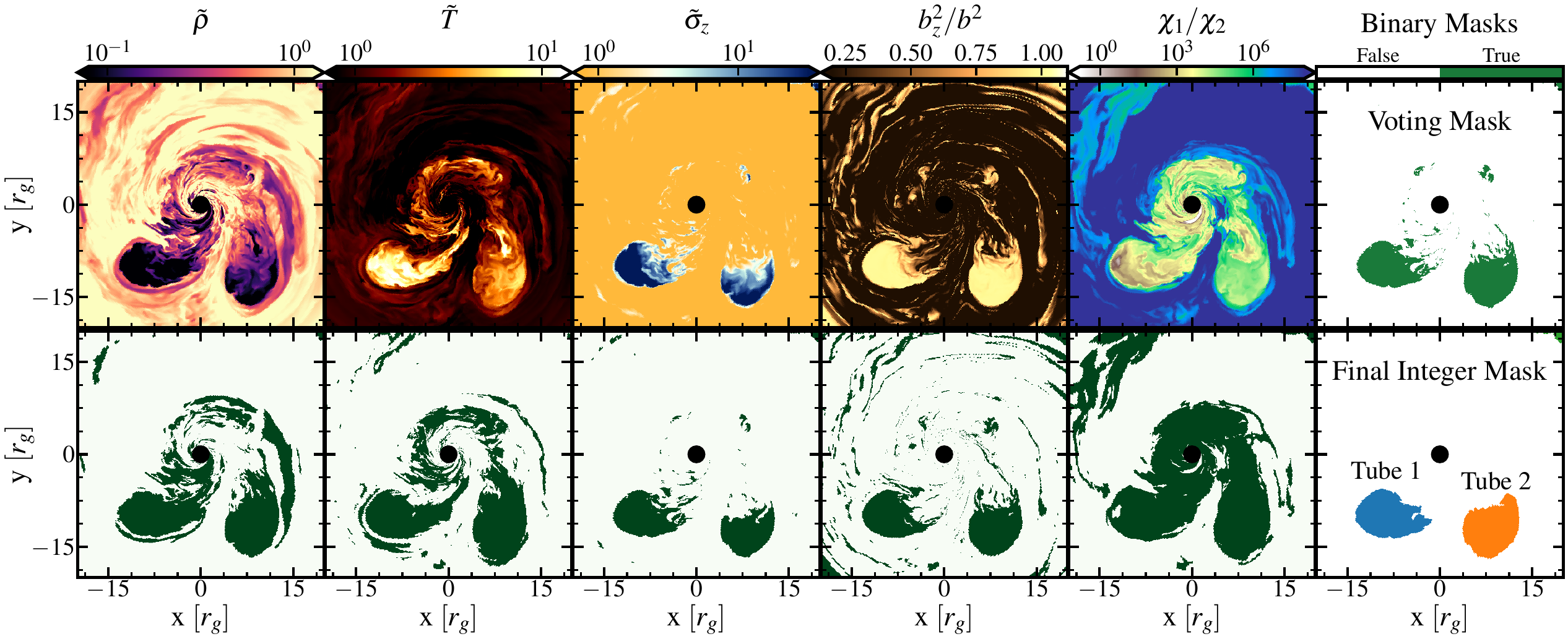}
    \caption{Equatorial slices of the five diagnostic quantities used to identify magnetic flux tubes (top row) and their relaxed-threshold binary masks (bottom row, green). From left to right: normalized density $\tilde{\rho}$, normalized temperature $\tilde{T}$, normalized vertical magnetization $\tilde{\sigma}_z$, vertical field fraction $b_z^2/b^2$, and tracer ratio $\chi_1/\chi_2$. The rightmost column shows the voting mask of cells satisfying at least four of the five criteria (top, green) and the final flux tube mask (bottom), with Tube~1 and Tube~2 in distinct colours.}
    \label{fig:flux-tube-finder}
\end{figure}

\setcounter{equation}{0}
We use five primary indicators of flux tube structure: the density $\rho$, temperature $T$, vertical magnetization $\sigma_z = b_z^2/\left(4\pi \rho c^2\right)$, vertical field fraction $b_z^2/b^2$, and the tracer ratio $\chi_1/\chi_2$. Rather than applying absolute thresholds, we normalize the first three quantities by their azimuthal and temporal averages to isolate deviations from the background accretion flow. For any variable $X$, we define $\bar{X} = \langle X \rangle_{\phi,\, t}$, averaged over all azimuthal cells at each output dump and then over $t = 5000$--$10{,}000\ r_g/c$, once the simulation has reached a quasi-steady state. The normalized quantities are then
\begin{equation}
    \tilde{\rho} = \rho / \bar{\rho}, \qquad
    \tilde{T} = T / \bar{T}, \qquad
    \tilde{\sigma}_z = \frac{b_z^2 / \bar{b}^2}{4\pi\tilde{\rho}c^2},
\end{equation}
which are used to construct diagnostic binary masks as shown in the second row of Figure~\ref{fig:flux-tube-finder}. We define two sets of thresholds for these masks. Strict thresholds seed the identification by isolating regions with the clearest contrast against the background accretion flow,
\begin{equation}
    \tilde{\rho} < 10^{-0.75}, \quad
    \tilde{T} > 10^{0.35}, \quad
    \tilde{\sigma}_z > 10^{0.9}, \quad
    \frac{b_z^2}{b^2} > 0.85, \quad
    10^{2.5} < \frac{\chi_1}{\chi_2} < 10^{6.0},
\end{equation}
while relaxed thresholds bound the subsequent three-dimensional expansion, defining the outer boundary of the tube,
\begin{equation}
    \tilde{\rho} < 10^{-0.4}, \quad
    \tilde{T} > 10^{0.15}, \quad
    \tilde{\sigma}_z > 10^{0.35}, \quad
    \frac{b_z^2}{b^2} > 0.65, \quad
    10^{1.6} < \frac{\chi_1}{\chi_2} < 10^{6.8}.
\end{equation}
All threshold values were determined empirically through iterative visual inspection and refinement. In both cases, a cell is considered a candidate flux tube member only if it satisfies at least four of the five conditions (Figure~\ref{fig:flux-tube-finder}, top right), which makes the identification robust against noisy cells that satisfy a single criterion by chance. We note that, because of this voting, the tracer bounds do not act as a hard cut, and the core-averaged $\chi_2$ of the tracked tubes extends beyond the range implied by these bounds in both directions (Figure~\ref{fig:plasma_properties_vs_radius}). The wind-fed simulations do not evolve these tracers, so for those runs we drop the tracer criterion and require a cell to satisfy at least three of the remaining four conditions, and we use the relaxed thresholds for both the seed identification and the three-dimensional expansion. We identify tubes in the wind-fed simulations at $t\geq50{,}000\,r_g/c$, with $\bar{X}$ averaged over the second half of each run, $t\gtrsim31{,}000\,r_g/c$.

Since flux tubes exhibit their strongest contrast with the accretion flow near the disk midplane, we begin identification in two dimensions with an equatorial slice of the strict voting mask, averaged over a thin slab of cells centred on the midplane. This slice is then cleaned in three steps. First, connected components that straddle the azimuthal periodic boundary are merged, ensuring that flux tubes are not artificially fragmented along the $\phi=0$ boundary. Components below a minimum size threshold are then discarded to remove isolated cells that passed the voting criterion by coincidence. Finally, morphological opening and closing operations smooth the mask and fill small gaps, yielding a clean set of midplane footprints, each of which is treated as a candidate flux tube.

The cleaned midplane footprints are used to seed three-dimensional magnetic field line streamlines. Seed points are sampled from each 2D footprint and integrated in both directions along the magnetic field using a second-order Runge--Kutta scheme. Integration is performed in the zero-angular-momentum observer (ZAMO; \citealt{Bardeen1972}) frame of Appendix~\ref{app:tetrads}, and each trajectory terminates upon leaving the region defined by the relaxed voting mask. All cells traversed by these field lines form the initial three-dimensional skeleton of the flux tube.

This skeleton is then expanded outward by iterative dilation, confined to a bounding box around each tube for computational efficiency. The dilation proceeds until it reaches the boundary of the relaxed mask, filling the volume between field lines. Since flux tubes can extend into the jet at large heights above the midplane, the field line tracing is crucial for assigning cells to the structure defined by their midplane footprint, preventing distinct tubes that converge at large heights from merging. A final hole-filling step ensures contiguous volumes.

Candidate tubes are then further filtered on two physical criteria. First, tubes whose mean radial position lies outside the range $[3, 100]$ $r_g$ are discarded, restricting the sample to structures in the near-horizon accretion flow. Second, tubes whose total volume falls below a minimum floor or exceeds 35\% of the total grid volume are removed. The former eliminates sub-resolution artifacts while the latter removes unphysically large regions that would otherwise stall the algorithm. The final output at each simulation dump is a labelled three-dimensional integer mask in which each surviving flux tube is assigned a unique identifier.

Physical properties are then computed for each tube in three spatial averaging regions: the midplane cross-section, a central core spanning the inner 20\% of the tube's polar extent, and the full three-dimensional volume. This allows us to assess which region best traces the flare emission and to compare properties such as density, temperature, magnetization $\sigma$, plasma $\beta$, and orbital velocity $u^\phi$ across the height of the tube. Magnetic field properties are computed in the comoving (fluid) frame.

\section{Tetrad Transformation}\label{app:tetrads}
\setcounter{equation}{0}
\subsection*{Comoving Tetrad Basis}
We construct a comoving tetrad $\{ e_{(0)}, e_{(1)}, e_{(2)}, e_{(3)} \}$ for a general metric $g_{\mu\nu}$, where $e_{(0)}$ is time-like and aligned with the fluid 4-velocity $u^\mu$, and $e_{(i)}$ ($i=1,2,3$) are spatial and orthonormal. The tetrad satisfies
\begin{equation}
    g_{\mu\nu} e_{(a)}^\mu e_{(b)}^\nu = \eta_{ab} = \mathrm{diag}(-1,1,1,1), \quad \text{for} \quad a,b=0,1,2,3,
\end{equation}
thereby defining a locally orthonormal frame for projecting fluid and field quantities. Since by definition, $u_\mu u^\mu = -1$, we define $e_{(0)}^\mu = u^\mu$.

To determine the other tetrad components, we first align test vectors along the coordinate basis vectors as initial guesses, $v_{(i)}^\mu = \delta^\mu_i$ for $i=1,2,3$, where the Kronecker delta $ \delta^\mu_i$ selects the coordinate basis vector aligned with the $i^{\text{th}}$ spatial direction. The spatial legs then follow from Gram--Schmidt orthonormalization, as described below.

For any vector $v^\mu$, its component orthogonal to another vector $w^\mu$ is given by
\begin{equation}
    v^{\prime \mu} = v^\mu - \frac{g_{\alpha\beta} v^\alpha w^\beta}{w_\sigma w^\sigma} w^\mu.
\end{equation}
Using this expression, and the fact that $u_\sigma u^\sigma = -1$, we obtain a new set of test vectors $v_i^{\prime \mu}$ that are all orthogonal to $e_{(0)}^\mu$
\begin{equation}\label{eq:primed-test-vec}
    v_i^{\prime \mu} = v_i^\mu + (g_{\alpha\beta} v_i^\alpha u^\beta) u^\mu.
\end{equation}
Normalizing the first of these primed test vectors gives the first spatial leg,
\begin{equation}
    e_{(1)}^\mu = \frac{v_1^{\prime \mu}}{\sqrt{g_{\rho\sigma} v_1^{\prime \rho} v_1^{\prime \sigma}}},
\end{equation}
which can be rewritten using the definition of the primed test vector (Equation~\eqref{eq:primed-test-vec}) as
\begin{equation}
    e_{(1)}^\mu = \frac{\delta_1^\mu + g_{1 \beta} u^\beta u^\mu}{\sqrt{g_{11} + g_{\rho 1} g_{1 \nu} u^\rho u^\nu}}.
\end{equation}

For the second spatial leg, we again start from the test vector $v_2^{\prime \mu}$ of Equation~\eqref{eq:primed-test-vec}, which is orthogonal to $e_{(0)}^\mu$ but not yet to $e_{(1)}^\mu$. We therefore remove its component along $e_{(1)}^\mu$,
\begin{equation}
v_2^{\prime\prime\mu}
=
v_2^{\prime\mu}
-
g_{\rho\sigma}v_2^{\prime\rho}e_{(1)}^\sigma
e_{(1)}^\mu.
\end{equation}
Using the orthonormality conditions and Equation~\eqref{eq:primed-test-vec}, this expression can be simplified to
\begin{equation}
v_2^{\prime\prime\mu}
=
\delta_2^\mu
+
(g_{2\nu}u^\nu)u^\mu
-
(g_{2\nu}e_{(1)}^\nu)\,e_{(1)}^\mu.
\end{equation}
By normalizing $v_2^{\prime\prime\mu}$, and once again invoking the orthogonal and normalization conditions, we arrive at our final expression for the second spatial leg of the tetrad
\begin{equation}
e_{(2)}^\mu
= \frac{v_2^{\prime\prime\mu}}{\sqrt{g_{\rho\sigma}v_2^{\prime\prime\rho}v_2^{\prime\prime\sigma}}}=
\frac{
\delta_2^\mu
+
(g_{2\nu}u^\nu)u^\mu
-
(g_{2\nu}e_{(1)}^\nu)e_{(1)}^\mu
}{
\sqrt{
g_{22}
+
g_{2\mu}g_{2\nu}u^\mu u^\nu
-
(g_{2\mu}e_{(1)}^\mu)^2
}
}.
\end{equation}

For brevity, we give only the result for the third spatial leg, the most algebraically demanding, obtained by orthonormalizing the test vector $v_3^{\prime \mu}$ of Equation~\eqref{eq:primed-test-vec} against $e_{(0)}^\mu$, $e_{(1)}^\mu$, and $e_{(2)}^\mu$:
\begin{equation}
e_{(3)}^\mu
=
\frac{
\delta_3^\mu
+
g_{3\nu} u^\nu u^\mu
-
\left( g_{3\nu} e_{(1)}^\nu \right) e_{(1)}^\mu
-
\left( g_{3\nu} e_{(2)}^\nu \right) e_{(2)}^\mu
}{
\sqrt{
g_{33}
+
\left( g_{3\mu} u^\mu \right)^2
-
\left( g_{3\mu} e_{(1)}^\mu \right)^2
-
\left( g_{3\mu} e_{(2)}^\mu \right)^2
}
}.
\end{equation}
This construction assumes that the coordinate basis vectors $\delta^\mu_i$ are linearly independent and spacelike in the region of interest. The resulting tetrad depends only on the covariant metric $g_{\mu\nu}$ and the contravariant four-velocity $u^\mu$, both of which are directly available in GRMHD codes such as \texttt{H-AMR}. As a result, this method avoids explicit metric inversion, reducing computational cost and enabling efficient evaluation of the tetrad across the full simulation domain.

\subsection*{ZAMO Tetrad Basis}

In addition to the comoving frame, it is often useful to construct a tetrad adapted to a ZAMO, whose angular momentum about the symmetry axis vanishes. We take this observer to have no radial or polar motion in our coordinates, $u^r=u^\theta=0$, so that only the $t$ and $\phi$ components of its 4-velocity are nonzero. In a stationary, axisymmetric spacetime, the vanishing of its angular momentum is then expressed as
\begin{equation}
p_\phi = g_{t\phi} u^t + g_{\phi\phi} u^\phi = 0.
\end{equation}

Solving for the azimuthal component of the 4-velocity yields
\begin{equation}
\label{eq:uphi_zamo_rewrite}
u^\phi = - \frac{g_{t\phi}}{g_{\phi\phi}} u^t.
\end{equation}
This relation shows explicitly that the ZAMO acquires a nonzero angular velocity due to frame dragging, even though its angular momentum vanishes.

The temporal component $u^t$ is determined from the normalization condition $g_{\mu\nu} u^\mu u^\nu = -1$. With only $u^t$ and $u^\phi$ nonzero, this becomes
\begin{equation}
g_{tt} (u^t)^2 + 2 g_{t\phi} u^t u^\phi + g_{\phi\phi} (u^\phi)^2 = -1.
\end{equation}
Substituting Equation~\eqref{eq:uphi_zamo_rewrite} into this expression, we obtain
\begin{equation}
\left( g_{tt} - \frac{g_{t\phi}^2}{g_{\phi\phi}} \right) (u^t)^2 = -1,
\end{equation}
which can be solved directly for $u^t$,
\begin{equation}
\label{eq:ut_zamo_rewrite}
u^t = \frac{1}{\sqrt{- \left( g_{tt} - \frac{g_{t\phi}^2}{g_{\phi\phi}} \right) }}.
\end{equation}
Substituting this result back into Equation~\eqref{eq:uphi_zamo_rewrite} then gives
\begin{equation}
\label{eq:uphi_zamo_final_rewrite}
u^\phi =
- \frac{g_{t\phi}}{g_{\phi\phi}}
\frac{1}{\sqrt{- \left( g_{tt} - \frac{g_{t\phi}^2}{g_{\phi\phi}} \right)}}.
\end{equation}

The ZAMO 4-velocity, which defines the timelike leg of the tetrad, can therefore be written compactly as
\begin{equation}
u^\mu_{(0)_{\mathrm{ZAMO}}}
=
\frac{
\delta^\mu_t
-
\frac{g_{t\phi}}{g_{\phi\phi}} \, \delta^\mu_\phi
}{
\sqrt{- \left( g_{tt} - \frac{g_{t\phi}^2}{g_{\phi\phi}} \right)}
}.
\end{equation}

To complete the ZAMO tetrad, we repeat the Gram--Schmidt construction above with $u^\mu \to u^\mu_{(0)_{\mathrm{ZAMO}}}$ throughout. The spatial legs are therefore given by the same expressions but are orthonormalized against the ZAMO timelike vector, and so differ from those of the comoving tetrad.

As in the comoving case, this construction requires only the covariant metric components, with no explicit matrix inversion. The resulting frame corresponds to a locally nonrotating observer, providing a natural reference for interpreting relativistic flows in rotating spacetimes.

\section{Derivation of the GRMHD Radial Momentum Equation}
\setcounter{equation}{0}
\label{app:momentum-derivation}

Here we derive, from conservation of the stress-energy tensor, the force terms used in the radial force balance of Section~\ref{sec:force-balance} and Figure~\ref{fig:force-balance}. In contrast to Appendix~\ref{app:tetrads}, we retain factors of $c$ and use Gaussian units here, so that $u^\mu u_\mu=-c^2$ and the magnetic energy density is $b^2/8\pi$.

\subsection{Projected Conservation of Stress-Energy}

The stress-energy tensor of a magnetized perfect fluid in CGS units is
\begin{equation}
  T^{\mu\nu}
  = \left(\rho + \frac{u + P}{c^{2}} + \frac{b^{2}}{4\pi c^{2}}\right)u^{\mu}u^{\nu}
  + \left(P + \frac{b^{2}}{8\pi}\right)g^{\mu\nu}
  - \frac{b^{\mu}b^{\nu}}{4\pi},
  \label{eq:SET}
\end{equation}
where $\rho$ is the rest-mass density, $u$ the internal energy density (not to be confused with the 4-velocity), $P$ the thermal pressure, and $b^{\mu}\equiv{}^{*}F^{\mu\nu}u_{\nu}/c$ the magnetic 4-vector defined through the dual Faraday tensor, so that $b^{2}\equiv b^{\mu}b_{\mu}$ is the invariant squared field strength, and $b^{2}/8\pi$ the magnetic energy density. Throughout this derivation we assume ideal MHD, under which the electric field vanishes in the fluid rest frame and $F^{\mu\nu}u_{\nu}=0$. This allows $T^{\mu\nu}$ to be written in terms of $b^{\mu}$ alone, whereas a non-ideal treatment would add resistive terms to both the stress-energy tensor and the induction equation. Defining the effective inertial density $w^{\star}\equiv\rho+(u+P)/c^{2}+b^{2}/4\pi c^{2}$ and the total pressure $p^{\star}\equiv P+b^{2}/8\pi$, Equation~\eqref{eq:SET} becomes $T^{\mu\nu} = w^{\star}u^{\mu}u^{\nu} + p^{\star}g^{\mu\nu} - b^{\mu}b^{\nu}/4\pi$.

With signature $(-,+,+,+)$ the 4-velocity obeys $u^{\mu}u_{\mu}=-c^{2}$, and the spatial projection operator orthogonal to $u^{\mu}$ takes the form
\begin{equation}
  h^{\alpha}{}_{\mu} = \delta^{\alpha}{}_{\mu} + \frac{u^{\alpha}u_{\mu}}{c^{2}}.
  \label{eq:proj}
\end{equation}
Three identities follow from this setup and are used repeatedly below. The normalization $u_{\mu}u^{\mu}=-c^{2}$ implies directly that the projector annihilates the 4-velocity, $h^{\alpha}{}_{\mu}u^{\mu}=0$, while differentiating the same normalization gives $u_{\mu}\nabla_{\nu}u^{\mu}=0$. Separately, the definition of $b^{\mu}$ combined with the antisymmetry of ${}^{*}F^{\mu\nu}$ guarantees the orthogonality $b^{\mu}u_{\mu}=0$.

Since $\nabla_{\nu}T^{\mu\nu}=0$ encodes both energy and momentum conservation, we isolate the momentum equations by contracting with $h^{\alpha}{}_{\mu}$. Substituting Equation~\eqref{eq:SET} then splits the projected equation into three contributions,
\begin{equation}
  h^{\alpha}{}_{\mu}\nabla_{\nu}T^{\mu\nu}
  = \underbrace{h^{\alpha}{}_{\mu}\nabla_{\nu}\!\left(w^{\star}u^{\mu}u^{\nu}\right)}_{\mathcal{T}_{I}}
  + \underbrace{h^{\alpha}{}_{\mu}\nabla_{\nu}\!\left(p^{\star}g^{\mu\nu}\right)}_{\mathcal{T}_{II}}
  - \underbrace{h^{\alpha}{}_{\mu}\nabla_{\nu}\!\left(\frac{b^{\mu}b^{\nu}}{4\pi}\right)}_{\mathcal{T}_{III}}
  = 0,
  \label{eq:projected}
\end{equation}
which we evaluate in turn. Since $h^{\alpha}{}_{\mu}$ depends on $u^{\mu}$, it is not covariantly constant and cannot be commuted past $\nabla_{\nu}$. We therefore apply it only after taking the divergence, so that no derivative of $h$ enters the calculation.

\paragraph{Fluid inertia.}
Expanding $\mathcal{T}_{I}$ with the Leibniz rule produces the two terms $w^{\star}u^{\nu}\nabla_{\nu}u^{\mu}$ and $u^{\mu}\nabla_{\nu}(w^{\star}u^{\nu})$, of which the second carries a free $u^{\mu}$ and is annihilated by the projector. Expanding the projector in the first leaves
\begin{equation}
  h^{\alpha}{}_{\mu}\,w^{\star}u^{\nu}\nabla_{\nu}u^{\mu}
  = w^{\star}u^{\nu}\!\left[\nabla_{\nu}u^{\alpha}
    + \frac{u^{\alpha}\overbrace{u_{\mu}\nabla_{\nu}u^{\mu}}^{=\,0}}{c^{2}}\right]
  = w^{\star}u^{\nu}\nabla_{\nu}u^{\alpha} \equiv w^{\star}a^{\alpha},
  \label{eq:TI}
\end{equation}
where $a^{\alpha}$ is the 4-acceleration.

\paragraph{Total pressure gradient.}
The metric is covariantly constant, so that $\nabla_{\nu}(p^{\star}g^{\mu\nu}) = \nabla^{\mu}p^{\star}$, and the projection gives
\begin{equation}
  \mathcal{T}_{II} = h^{\alpha}{}_{\mu}\nabla^{\mu}p^{\star}
  = \nabla^{\alpha}p^{\star} + \frac{u^{\alpha}u^{\mu}\nabla_{\mu}p^{\star}}{c^{2}}.
  \label{eq:TII}
\end{equation}
The second term removes the time-like part of the gradient, leaving a purely spatial one.

\paragraph{Magnetic stress.}
Expanding $\mathcal{T}_{III}$ with the Leibniz rule yields $b^{\nu}\nabla_{\nu}b^{\mu}$ and $b^{\mu}\nabla_{\nu}b^{\nu}$. The second of these reduces immediately to $b^{\alpha}\nabla_{\nu}b^{\nu}/4\pi$, since $b^{\mu}u_{\mu}=0$ kills the second piece of the projector. The first gives
\begin{equation}
  \frac{1}{4\pi}h^{\alpha}{}_{\mu}\,b^{\nu}\nabla_{\nu}b^{\mu}
  = \frac{1}{4\pi}\left(b^{\nu}\nabla_{\nu}b^{\alpha}
    + \frac{u^{\alpha}u_{\mu}b^{\nu}\nabla_{\nu}b^{\mu}}{c^{2}}\right),
\end{equation}
in which the remaining contraction is obtained by differentiating $u_{\mu}b^{\mu}=0$ along $b^{\nu}$ to find $u_{\mu}\,b^{\nu}\nabla_{\nu}b^{\mu} = -b_{\mu}\,b^{\nu}\nabla_{\nu}u^{\mu}$. Combining the two sub-terms then gives
\begin{equation}
  \mathcal{T}_{III}
  = \frac{1}{4\pi}\left(b^{\nu}\nabla_{\nu}b^{\alpha}
    + b^{\alpha}\nabla_{\nu}b^{\nu}
    - \frac{u^{\alpha}b_{\mu}b^{\nu}\nabla_{\nu}u^{\mu}}{c^{2}}\right).
  \label{eq:TIII}
\end{equation}

\paragraph{Assembled momentum equation.}
Summing $\mathcal{T}_{I}+\mathcal{T}_{II}-\mathcal{T}_{III}=0$ and collecting the $u^{\alpha}$ frame corrections yields
\begin{equation}
  w^{\star}a^{\alpha}
  + \nabla^{\alpha}p^{\star}
  + \frac{u^{\alpha}}{c^{2}}\!\left(u^{\mu}\nabla_{\mu}p^{\star}
    + \frac{b_{\mu}b^{\nu}\nabla_{\nu}u^{\mu}}{4\pi}\right)
  - \frac{b^{\nu}\nabla_{\nu}b^{\alpha}}{4\pi}
  - \frac{b^{\alpha}\nabla_{\nu}b^{\nu}}{4\pi}
  = 0.
  \label{eq:momentum_final}
\end{equation}
Each term carries a clear physical interpretation. The inertial term $w^{\star}a^{\alpha}$ contains the gravitational, centrifugal, and frame-dragging forces, all of which enter through the Christoffel symbols, while $\nabla^{\alpha}p^{\star}$ is the combined thermal and magnetic pressure gradient. The term $b^{\nu}\nabla_{\nu}b^{\alpha}/4\pi$ is the magnetic tension arising from field-line curvature, and the $u^{\alpha}/c^{2}$ bracket gathers the frame corrections that enforce spatiality, all of which vanish in the Newtonian limit.

\subsection{Expansion Along a Coordinate Direction}

Equation~\eqref{eq:momentum_final} holds for any free index $\alpha$, so we set $\alpha=i$ and expand each covariant derivative into partial derivatives and Christoffel symbols. This gives $a^{i} = u^{\nu}\partial_{\nu}u^{i} + \Gamma^{i}_{\mu\nu}u^{\mu}u^{\nu}$ for the inertia, $\nabla^{i}p^{\star} = g^{i\nu}\partial_{\nu}p^{\star}$ for the pressure gradient, and $b^{\nu}\nabla_{\nu}b^{i} = b^{\nu}\partial_{\nu}b^{i} + \Gamma^{i}_{\mu\nu}b^{\mu}b^{\nu}$ for the tension. Within the frame-correction bracket we have $u^{\mu}\nabla_{\mu}p^{\star} = u^{\mu}\partial_{\mu}p^{\star}$ along with $b_{\mu}b^{\nu}\nabla_{\nu}u^{\mu} = b_{\mu}b^{\nu}\partial_{\nu}u^{\mu} + b_{\mu}b^{\nu}\Gamma^{\mu}_{\nu\lambda}u^{\lambda}$. The magnetic divergence is most conveniently written using $\nabla_{\nu}b^{\nu} = (-g)^{-1/2}\partial_{\nu}(\sqrt{-g}\,b^{\nu})$, which gives $b^{i}\nabla_{\nu}b^{\nu} = b^{i}(-g)^{-1/2}\partial_{\nu}(\sqrt{-g}\,b^{\nu})$. This last identity applies only to pure divergences with all indices contracted, so the tension term and the inner term of the relativistic correction, both of which carry free or mixed index structure, are left in covariant form.

We substitute these expansions into Equation~\eqref{eq:momentum_final}, write $p^{\star} = P + b^{2}/8\pi$ explicitly, and split $\Gamma^{i}_{\mu\nu}u^{\mu}u^{\nu}$ into time--time, time--space, and space--space parts, with $t$ denoting the time coordinate and $j,k$ running over spatial indices. This gives the full force balance,
\begin{equation}
\begin{aligned}
\underbrace{w^{\star}u^{\nu}\partial_{\nu}u^{i}}_{\text{advection}}
&=
-\underbrace{w^{\star}\Gamma^{i}_{tt}(u^{t})^{2}}_{\text{gravity}}
-\underbrace{2w^{\star}\Gamma^{i}_{tj}u^{t}u^{j}}_{\text{frame dragging}}
-\underbrace{w^{\star}\Gamma^{i}_{jk}u^{j}u^{k}}_{\text{centrifugal}}
-\underbrace{g^{i\nu}\partial_{\nu}P}_{\text{thermal pressure}}
-\underbrace{g^{i\nu}\partial_{\nu}\!\left(\dfrac{b^{2}}{8\pi}\right)}_{\text{magnetic pressure}} \\[4pt]
&\quad
-\underbrace{\dfrac{u^{i}}{c^{2}}\!\left(
u^{\mu}\partial_{\mu}p^{\star}
+\dfrac{b_{\mu}b^{\nu}\nabla_{\nu}u^{\mu}}{4\pi}
\right)}_{\text{relativistic correction}}
+\underbrace{\dfrac{b^{\nu}\nabla_{\nu}b^{i}}{4\pi}}_{\text{magnetic tension}}
+\underbrace{\dfrac{b^{i}}{4\pi\sqrt{-g}}\,
\partial_{\nu}\!\left(\sqrt{-g}\,b^{\nu}\right)}_{\text{magnetic divergence}}.
\end{aligned}
\label{eq:full_force_balance}
\end{equation}

Two of these terms warrant further comment. The relativistic correction is suppressed by $u^{r}/c^{2}$ and is therefore negligible for the near-circular orbits relevant to our analysis. The magnetic divergence term, by contrast, does not vanish. The homogeneous Maxwell equation $\nabla_{\nu}{}^{*}F^{\mu\nu}=0$ enforces the 3+1 spatial constraint $\partial_{i}(\sqrt{-g}\,B^{i})=0$, which is a distinct statement from $\nabla_{\nu}b^{\nu}=0$. Since $b^{\mu}\equiv{}^{*}F^{\mu\nu}u_{\nu}/c$, its four-divergence instead reads
\begin{equation}
  \nabla_{\mu}b^{\mu}
  = \frac{1}{c}\Big[\underbrace{(\nabla_{\mu}{}^{*}F^{\mu\nu})u_{\nu}}_{=\,0}
    + {}^{*}F^{\mu\nu}\nabla_{\mu}u_{\nu}\Big],
\end{equation}
where the surviving term is the fluid vorticity contracted with the dual field tensor, which is generically nonzero for a magnetized fluid in curved spacetime. We therefore retain this term when evaluating the balance from our simulation data, though we omit it from Figure~\ref{fig:force-balance} since it is negligible. Finally, we evaluate Equation~(\ref{eq:full_force_balance}) on single snapshots, which do not allow time derivatives to be estimated, and therefore retain derivatives along $r$ and $\theta$ only. Neglecting azimuthal derivatives as well is consistent with this: a tube orbiting at $\Omega_{\rm t}$ is approximately steady in its rotating frame, so $\partial_t\approx-\Omega_{\rm t}\partial_\phi$ and the two cancel in the advection term for plasma co-moving with the tube, while the pressure terms they contribute are suppressed by the small off-diagonal metric components $g^{r\phi}$ and $g^{rt}$. The only term omitted without such justification is the azimuthal magnetic tension, $b^{\phi}\partial_{\phi}b^{r}$.

\subsection{Azimuthal Averaging and Uncertainties}\label{app:force-averaging}
The profiles of Figure~\ref{fig:force-balance} use an adaptive azimuthal average that keeps tube and disk material separated. Inside the tube's radial extent, the average at each radius is taken only over the azimuthal slices that contain the tube at that radius, so the tube signal is never diluted by ambient disk material. Outside the tube, it is taken over all azimuthal slices excluding any other identified tubes, so that the profile reflects the ambient, tube-free disk. Far fewer $\phi$ slices therefore contribute inside the tube than outside it. To quantify the resulting uncertainty, at each outside-tube radius we apply a block bootstrap, repeatedly drawing random subsets of $\phi$ slices matching the typical in-tube count (its 25th percentile at that phase), and take the 16th--84th percentile spread of the resulting means as the shaded bands.

\section{Magnetic Power Spectra}\label{app:spectra}
\setcounter{equation}{0}
The spectra of Figure~\ref{fig:turb_spectrum} are computed for a single snapshot of the prograde torus simulation in a cube spanning $-18\leq x,y\leq-5\,r_g$ and $|z|\leq6.5\,r_g$ ($L=13\,r_g$), the largest cube centred on the midplane whose cross-section fits within the tube. We project the comoving magnetic field onto the comoving orthonormal tetrad of Appendix~\ref{app:tetrads}, and then rotate the resulting $(\hat{r},\hat{\theta},\hat{\phi})$ components into Cartesian $(\hat{x},\hat{y},\hat{z})$ components using the local values of $\theta$ and $\phi$, so that the three components point in fixed directions across the cube. We interpolate each component trilinearly in the native coordinates $(\ln r,\theta,\phi)$ onto a uniform grid of $N=256$ points per side. The resulting spacing, $L/N\approx0.05\,r_g$, is comparable to the median native cell sizes in the cube ($0.04$--$0.08\,r_g$, depending on direction) and a factor of $\sim3$ finer than the largest native cells ($0.16\,r_g$), so the resolved range of the spectra is limited by the native grid rather than by the resampling.

After subtracting the box average of each component, $\langle\mathbf b\rangle$, which is vertical to within $5^\circ$, we taper the fluctuations $\delta\mathbf b=\mathbf b-\langle\mathbf b\rangle$ with a separable Tukey window $w(\mathbf x)$ of taper fraction 0.5. Since the field is not periodic across the box, the window suppresses the discontinuities at the box edges that would otherwise leak spurious power to high $k$. We then compute the discrete Fourier transform
\begin{equation}
    \delta\hat{\mathbf b}(\mathbf k)=\frac{1}{N^3}\sum_{\mathbf x}w(\mathbf x)\,\delta\mathbf b(\mathbf x)\,e^{-i\mathbf k\cdot\mathbf x},
    \label{eq:fft}
\end{equation}
with wavenumbers $\mathbf k=2\pi\mathbf n/L$ for integer vectors $\mathbf n$, normalized so that $\sum_{\mathbf k}|\delta\hat{\mathbf b}|^2$ equals the mean-square windowed fluctuation. The magnetic power spectrum is the sum over spherical shells $S_k$ of width $\Delta k=2\pi/L$, containing the modes with $k-\Delta k/2\leq|\mathbf k'|<k+\Delta k/2$ for $k=n\,\Delta k$ and $n=1,\dots,N/2$,
\begin{equation}
    P(k)=\frac{1}{\langle w^2\rangle\,\Delta k}\sum_{\mathbf k'\in S_k}\big|\delta\hat{\mathbf b}(\mathbf k')\big|^2,
    \label{eq:Pk}
\end{equation}
where dividing by $\langle w^2\rangle\approx0.32$, the mean of $w^2$ over the box, restores the power removed by the window. These shells contain 99.7\% of the total power, the remainder lying in the corner modes beyond the Nyquist sphere. We omit the final four shells from Figure~\ref{fig:turb_spectrum}, since the last, $n=N/2$, contains only half of its modes and those immediately below it are affected by the grid. The $P(k_\perp)$ and $P(k_\parallel)$ spectra are formed in the same way, summing the power at each $k_\perp=(k_x^2+k_y^2)^{1/2}$ over all $k_\parallel=|k_z|$, and vice versa, with $z$ along the mean field.

The inertial range marked in Figure~\ref{fig:turb_spectrum} spans shells $n=5$--20 ($k\approx2.4$--$10\,r_g^{-1}$). The two reference scales in Figure~\ref{fig:turb_spectrum} are $k_{\rm tube}=2\pi/(\sqrt2L)$, whose wavelength matches the box diagonal and hence the tube diameter, and $k_{\rm grid}=\pi N/L\approx62\,r_g^{-1}$, the Nyquist wavenumber of the uniform grid. We note that the median native cell has a largest side of $\approx0.08\,r_g$, so that the spectra above $k\approx38\,r_g^{-1}$ are set partly by the interpolation, well within the dissipation range.


\bibliography{references}{}
\bibliographystyle{aasjournalv7}



\end{document}